\let\kernelenddocument\enddocument
\documentclass[bibauthoryear]{aa}
\let\enddocument\kernelenddocument
\usepackage{amsmath,graphicx}
\usepackage[hidelinks]{hyperref}

\newcommand{\cepKms}[1]{#1\,{\rm km\,s^{-1}}}
\newcommand{\kms}{\,{\rm km\,s^{-1}}}
\newcommand{\surf}{\,M_\odot\,{\rm pc}^{-2}}
\newcommand{\vc}{v_{\rm c}}
\makeatletter
\renewcommand*\aa@pageof{, page \thepage{} of \pageref*{LastPage}}
\AddToHook{enddocument/afterlastpage}{%
  \begingroup\advance\c@page\m@ne
  \immediate\write\@auxout{\string\newlabel{LastPage}{{\thepage}{\thepage}{}{page.\thepage}{}}}%
  \endgroup}
\makeatother
\begin{document}
\title{The Milky Way circular velocity curve traced by classical Cepheids in Gaia DR4}
\titlerunning{The Milky Way rotation curve from classical Cepheids}
\author{Giacomo Monari}
\institute{Universit\'e de Strasbourg, CNRS, UMR 7550, Observatoire astronomique de Strasbourg, 11 rue de l'Universit\'e, 67000 Strasbourg, France}
\date{}
\abstract
{Recent measurements of the Milky Way rotation curve from giant stars suggest a steep decline beyond 19 kpc, with important implications for the mass of the Galactic halo.}
{I aim to measure the circular velocity curve of the Milky Way out to the largest Galactocentric radii accessible with classical Cepheids in Gaia DR4 and to determine how rapidly the circular speed falls in the outer disc.}
{I combine mid-infrared distances with Gaia DR4 astrometry and line-of-sight velocities for 1893 classical Cepheids. I fit their in-plane velocities with a Shu distribution function, allowing for local variations in the circular speed while fitting the Solar position and motion. I use backward orbit integrations to model the response to a rotating bar and spiral arms.}
{With the GRAVITY and Sgr~A* priors, I obtain a local circular speed of $230.8^{+1.2}_{-1.0}\kms$. The circular speed rises by $8.0\pm1.1\kms$ between 10.5 and 13 kpc and falls by $14.6^{+2.8}_{-2.9}\kms$ between 13 and 19 kpc. Both features persist when I relax the Solar priors or include the bar and spiral arms. At 22 kpc the reference axisymmetric model yields $\vc=222.5^{+4.8}_{-5.1}\kms$.}
{The Cepheids favour a relatively high circular speed in the outer disc and show little evidence for the onset of a Keplerian decline near 19 kpc. The small number of stars beyond 20 kpc limits the precision with which I can measure the slope there.}
\maketitle
\section{Introduction}

The circular speed, $\vc(R)$, is the speed a star would need to follow a circular orbit of radius $R$ in the Galactic mid-plane if the mass distribution of the Milky Way were axisymmetric. Along such an orbit, gravity supplies the inward acceleration $\vc^2(R)/R$. The further out in the disc we can measure this speed, the further we can trace the gravitational influence of the Galaxy beyond the bulk of its luminous matter. In the presence of a bar and spiral arms, I use the same relation to define $\vc$ in terms of the azimuthally averaged radial force.

From our vantage point within the disc, even the local value of the circular speed is difficult to measure. We observe velocities relative to the Sun, which has its own motion with respect to a circular orbit at the Solar radius $R_0$. I refer to the frame moving along this orbit as the local standard of rest (LSR)\footnote{I use the dynamical definition of the LSR. The kinematic LSR, sometimes adopted in earlier work, is defined by the mean motion of a specified population of nearby stars.}. If $V_\odot$ is the component of the Solar peculiar velocity in the direction of Galactic rotation, the total azimuthal velocity of the Sun is $V_{\phi,\odot}=v_0+V_\odot$, where $v_0=\vc(R_0)$.

Assuming that Sgr~A* is at rest at the Galactic centre, its apparent motion in Galactic longitude measures $V_{\phi,\odot}/R_0$ \citep{reid20}. With an independent distance to the Galactic centre from the orbit of S2 \citep{gravity21}, one can therefore determine how fast the Sun moves around the Galaxy. How much of this motion to attribute to $v_0$ is a more subtle question. Nearby stars generally lag behind the LSR by an amount that depends on the population used to measure the Solar motion \citep{schonrich10}. The difference can be appreciable. For instance, \citet{bovy12} inferred $v_0=218\pm6\kms$ and $V_{\phi,\odot}=242^{+10}_{-3}\kms$ in the same fit to APOGEE line-of-sight velocities.

Much of our early knowledge of Galactic rotation beyond the Solar neighbourhood came from observations of interstellar gas. Inside the Solar circle, the terminal velocity along a given line of sight can be associated with the tangent point, provided the gas follows circular orbits and the angular speed decreases outwards. The great advantage of this method is that the Galactocentric radius of the tangent point follows from the longitude and $R_0$ alone. Beyond the Solar circle this advantage is lost. To trace the rotation curve into the outer disc, \citet{fich89} and \citet{brand93} used distances to H\,II regions associated with molecular clouds. Already in these data, \citet{brand93} found coherent departures from circular motion superposed on an approximately flat outer curve.

The extent to which the rotation curve is measured directly matters when interpreting Galactic mass models. Quite different combinations of stellar disc and dark halo can reproduce the same local constraints \citep{db98,bt08}. In the self-consistent models of \citet{binneyvasiliev23}, for instance, most of the stellar kinematics used in the fit lie between 6 and 12 kpc. The gradual decline from about $237\kms$ at the Sun to $220\kms$ at 20 kpc is thus largely a prediction in the outer disc, where more distant stars can put it to the test.

Classical Cepheids have long been used to trace Galactic rotation \citep{joy39,caldwell87}. Their period--luminosity relation provides distances well beyond the reach of precise individual parallaxes, and their small random velocities keep the correction for asymmetric drift small. With only 48 distant Cepheids, \citet{pont97} traced Galactic rotation to about twice the Solar radius. More recently, using Gaia kinematics and mid-infrared distances for 773 Cepheids, \citet{mroz19} measured a gradient of $-1.34\pm0.21\kms\,{\rm kpc}^{-1}$ over 4--20 kpc. Analyses of much larger samples of red giants also favoured a gentle average decline \citep{eilers19,zhou23}.

An average gradient over much of the disc can, however, conceal considerable radial structure. Using 903 Cepheids from Gaia DR3, \citet{feng26} found a minimum in $\vc$ near 10--11 kpc followed by a maximum at 13--14 kpc. A separate question is what happens beyond 19 kpc. From giant stars, \citet{jiao23} inferred a fall of about $30\kms$ between 19.5 and 26.5 kpc, which they interpreted as the onset of a Keplerian decline. \citet{ou24} also found a steepening at large radii. Whether the circular speed remains high this far out has important consequences for the mass one assigns to the Galactic halo.

The youth of the Cepheids, which makes them attractive tracers of circular motion, also complicates this measurement. Many still trace the spiral arms \citep{drimmel25}. If most of the Cepheids at a given radius lie along one arm segment, a coherent motion of a few kilometres per second could mimic a feature in the rotation curve. Galactocentric radial velocities offer a way to investigate this possibility. A local maximum in $\vc$ is compatible with zero mean radial motion in an axisymmetric disc in equilibrium, whereas a rotating perturbation generally affects both velocity components.

My aim in this work is to trace the circular velocity curve of the Milky Way as far into the outer disc as the classical Cepheids in Gaia DR4 allow. I combine infrared distances with Gaia astrometry and line-of-sight velocities for 1893 stars (Sect.~\ref{sec:data}). I fit the joint distribution of their radial and azimuthal velocities, first in an axisymmetric potential and then in the presence of a rotating bar and spiral arms (Sect.~\ref{sec:methods}). I examine how the inferred curve changes with the Solar reference frame and the treatment of streaming (Sect.~\ref{sec:results}), and discuss its implications for the mass distribution of the Galaxy (Sect.~\ref{sec:discussion}).

\section{Data}\label{sec:data}

\subsection{Photometric distances to classical Cepheids}

Classical Cepheids provide a distance estimate through their pulsation periods even where the trigonometric parallax is poorly measured. I denote heliocentric distance by $s$ and cylindrical Galactocentric radius by $R$. Changing $s$ changes both the position of a star and the transverse velocity inferred from its proper motion.

I start from a parent catalogue containing the 3424 stars with distances derived by \citet[][Sect.~III]{skowron25} from the Wide-field Infrared Survey Explorer (WISE). I use their published distances $s_{\rm W}$ and uncertainties $e_s$. 

\subsection{Cross-identification and sample selection}

I associated the catalogue Gaia DR3 identifiers with Gaia DR4 counterparts using the DR3--DR4 neighbourhood table and retained associations flagged as probable. The resulting cross-match contains 3411 DR4 sources. I required a classical-Cepheid classification (\texttt{DCEP}) in the DR4 \texttt{vari\_cepheid} table \citep{ripepi26}. This selection retains 3038 sources. The other matches comprise 221 type-II Cepheids, 47 anomalous Cepheids, and 105 sources without an entry in that table.

I used the sky positions, parallaxes, proper motions, and radial velocities from \texttt{gaia\_source} \citep{gaiadr4}. Here $\ell$ and $b$ are Galactic longitude and latitude. The renormalised unit weight error (RUWE) measures the quality of the astrometric fit. I selected stars with available proper motions and
associated uncertainties, $0<\mathrm{RUWE}<1.4$, and $|b|<5^\circ$. I required the catalogue line-of-sight velocity (RV) to have a quoted uncertainty no larger than $\cepKms{10}$ and at least eight RV transits. I used the catalogue field \texttt{radial\_velocity}, whose provenance can vary between sources. These cuts yield 1893 stars with usable RVs and 722 further classical Cepheids with usable astrometry. I use these 1893 stars in all dynamical fits. The sample spans all four Galactic quadrants and includes the inner disc. I imposed no Galactocentric radial cut on this sample.

The 722 stars without an accepted RV include stars that fail the RV quality cuts. Each supplies only one projected in-plane velocity. I impose no cut on fractional parallax precision. I use the quoted RV errors without extra scatter for pulsation or orbital motion. The broad velocity component described below can accommodate extreme velocities but cannot correct a systematic offset in the catalogue RVs.

\begin{figure*}
\centering\includegraphics[width=.83\textwidth]{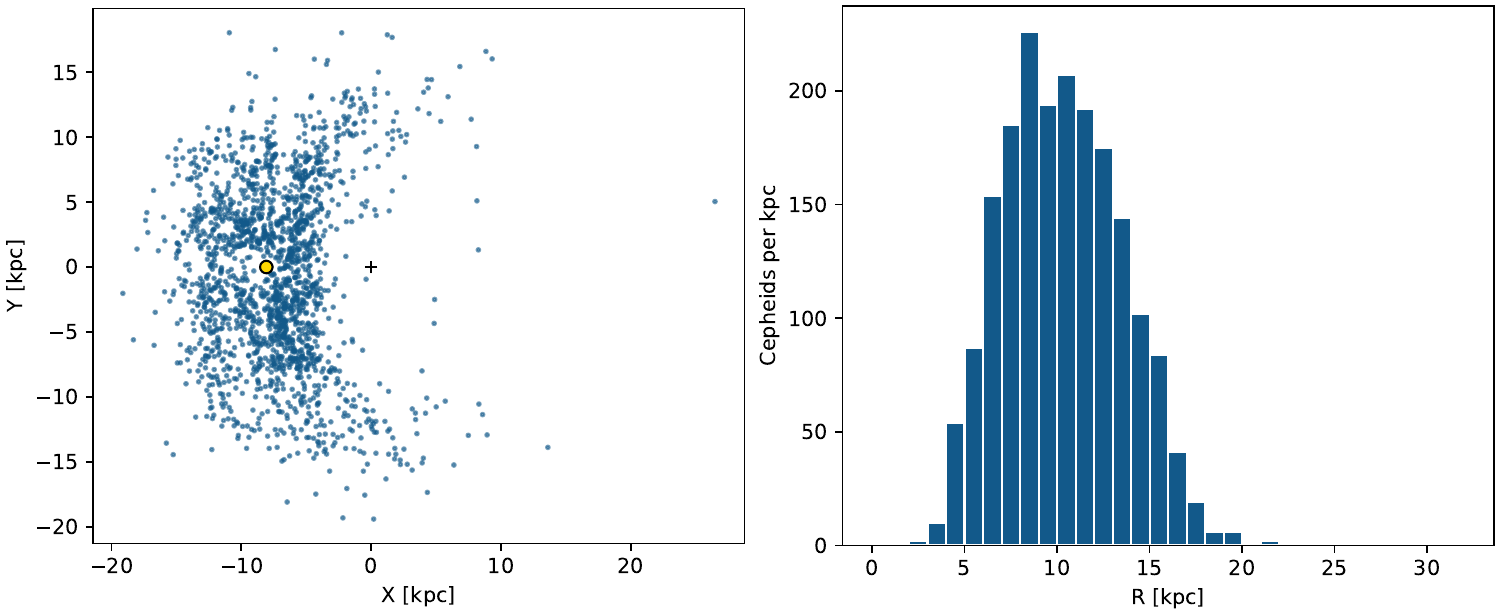}
\caption{The 1893 classical Cepheids with accepted radial velocities in the reference axisymmetric maximum a posteriori (MAP) frame. Left: median planar positions; the Sun lies at negative $x$ and the Galactic centre at the origin. Right: counts in 1 kpc bins of median Galactocentric radius.}
\label{fig:footprint}
\end{figure*}
Figure~\ref{fig:footprint} shows the radial and azimuthal coverage used to fit the force field. Each star contributes once to the histogram.

\subsection{Updating the distance with Gaia astrometry}

Let $\mathcal N(x;\mu,\sigma^2)$ denote a normal probability density function (pdf) of mean $\mu$ and variance $\sigma^2$, and $G_{\rm N}$ the standard normal cumulative distribution function. I represent the photometric information by a pdf in $s>0$,
\begin{equation}
 q_{\rm W}(s) = \frac{1}{s}\mathcal{N}\!\left(\ln(s/s_{\rm W});0,\sigma_y^2\right),
\end{equation}
where
\begin{equation}
 \sigma_y = \frac{\operatorname{asinh}(e_s/s_{\rm W})}{G_{\rm N}^{-1}(0.84)}.
\end{equation}
This gives median $s_{\rm W}$ and half the separation of the 16th and 84th percentiles equal to $e_s$. The lognormal shape approximates the effect of Gaussian errors in distance modulus.

I subtract the Gaia field \texttt{tentative\_parallax\_bias} from the measured parallax to obtain $\hat\varpi$. Writing $s$ in kpc and parallaxes in mas, the geometric parallax is $1/s$. For star $i$ I use Bayes' theorem to obtain
\begin{equation}
 q_i(s) = \frac{q_{{\rm W},i}(s)L_{\varpi,i}(s)}
 {\int_0^\infty q_{{\rm W},i}(u)L_{\varpi,i}(u)\,{\rm d}u},
 \label{eq:distance}
\end{equation}
where the likelihood is
\begin{equation}
 L_{\varpi,i}(s) = \mathcal N(\hat\varpi_i;1/s,\sigma_{\varpi,i}^2).
\end{equation}
Here $\sigma_{\varpi,i}$ is the quoted parallax error. This update allows negative parallax measurements, and assumes independent photometric and astrometric errors at fixed distance and calibration. The parallax correction and the covariances of parallax and the two proper-motion components were available for all 2615 stars.

Over these stars the median fractional half-width, $(s_{84}-s_{16})/(2s_{50})$, decreases from 3.98 to 3.74 per cent, where $s_p$ denotes percentile $p$. For the 46 stars placed beyond $R=18$ kpc using $s_{\rm W}$ and a fiducial Sun--centre distance of 8.277 kpc, it remains 3.96 per cent to the quoted precision. The median absolute fractional shift of the distance median is 0.18 per cent in this subset. The outer rotation curve therefore depends primarily on the photometric distance scale.

\section{Methods}\label{sec:methods}

\subsection{Conditional inference and Bayes' theorem}

I seek the radial force of the axisymmetric potential while allowing coherent motions to shift the distribution of stellar velocities. Let $M$ label the dynamical model and $\theta$ its parameters. Denote the measured longitudinal proper motions and available RVs by $D$, and the directions, photometric information, measured parallaxes, error model and sample selection by $I$. Bayes' theorem gives
\begin{equation}
 p(\theta\mid D,I,M) = \frac{\mathcal L_M(\theta)\,\pi_M(\theta)}{Z_M},
\end{equation}
\begin{equation}
 Z_M = \int \mathcal L_M(\theta)\,\pi_M(\theta)\,{\rm d}\theta ,
 \label{eq:evidence}
\end{equation}
where $\pi_M$ is the prior including any external Solar constraints, $\mathcal L_M=p(D\mid I,\theta,M)$ is the likelihood, and $Z_M$ is the marginal likelihood or evidence. The maximum a posteriori estimate (MAP) maximises $p(\theta\mid D,I,M)$ in $\theta$ space. 

For independent stars the product rule and marginalisation over the unknown distances give
\begin{equation}
 \mathcal L_M(\theta) = \prod_{i=1}^{N}\mathcal L_i(\theta),
\end{equation}
\begin{equation}
 \mathcal L_i(\theta) = \int_0^\infty q_i(s)\,
 p(D_i\mid s,I_i,\theta,M)\,{\rm d}s,
 \label{eq:total}
\end{equation}
where the index $i$ refers to the $i$-th star of the sample.
In Eq.~\eqref{eq:total} I adopt the fixed distance distribution $q_i(s)$ from Eq.~\eqref{eq:distance} to represent $p(s\mid I_i,\theta,M)$. This is a modelling choice. A spatial population model would generally make $p(s\mid I_i,\theta,M)$ depend on the tracer density and survey selection. Here the number of stars in a volume supplies no likelihood term, because I assume that selection at a given position and measurement information is independent of the modelled velocities.

\subsection{From heliocentric observables to planar velocities}

For each stellar draw at Galactic longitude $\ell$, latitude $b$ and heliocentric distance $s$, I use the Astropy transformation to a Cartesian Galactocentric frame. In this frame the Sun is on the negative $x$ side of the centre, $y$ points along Galactic rotation at the Sun, and $z$ increases towards the Northern Galactic pole. The Solar position and velocity vectors in this frame are
\begin{equation}
 \vec r_\odot = (-\sqrt{R_0^2-z_\odot^2},0,z_\odot) \approx (-R_0,0,z_\odot),
\end{equation}
and
\begin{equation}
 \vec v_\odot = (U_\odot,V_{\phi,\odot},W_\odot).
\end{equation}
In my models, I update the frame with the fitted Sun--Galactic centre distance $R_0$, Solar velocity towards the centre $U_\odot$ and total Solar azimuthal speed $V_{\phi,\odot}$. I fix the Solar height $z_\odot=20.8$ pc \citep{bennett19} and vertical speed $W_\odot=8.59\kms$. The cylindrical radius $R$ and azimuth $\phi$ are defined as
\begin{equation}
 R = \sqrt{x^2+y^2},\qquad \phi=\operatorname{atan2}(y,-x),
\end{equation}
with the azimuth increasing from the Galactic centre--Sun line in the direction of rotation.

Let $v_R$ and $v_\phi$ be the Galactocentric radial and tangential velocities. These are
obtained from the Galactocentric Cartesian velocities
$(v_x,v_y)$ as
\begin{equation}
v_R=\frac{xv_x+yv_y}{R},
\quad
v_\phi=\frac{yv_x-xv_y}{R}.
\end{equation}
With this convention, $v_R$ is positive outwards and
$v_\phi$ is positive in the direction of Galactic rotation. 
I infer the radial and azimuthal velocities from the heliocentric line-of-sight velocity $u$ (positive away from the Sun) and longitudinal proper motion $\mu=\dot\ell\cos b$, assuming $v_z=0$ (see Appendix~\ref{sec:warp}). The transverse speed is $Ks\mu$, where $K=4.74047$ converts kpc $\times$ mas\,yr$^{-1}$ to km\,s$^{-1}$. 

At fixed position and Solar parameters, let $T$ denote the velocity projection matrix,
\begin{equation}
 T=\frac{\partial(u,Ks\mu)}{\partial(v_R,v_\phi)}.
\end{equation}
The Solar velocity enters the offset of this affine transformation. In particular, setting the stellar $v_z$ to zero still leaves a contribution from $W_\odot$ to $u$. The Jacobian converting the planar velocity pdf to a pdf in $(u,\mu)$ is
\begin{equation}
 \mathcal J=\left|\det\frac{\partial(v_R,v_\phi)}{\partial(u,\mu)}\right|
 =\frac{Ks}{|\det T|}\simeq\frac{Ks}{|\cos b|}.
 \label{eq:jac}
\end{equation}

\subsection{Axisymmetric potential and circular speed}

I describe the Galactic mid-plane gravitational potential as
\begin{equation}
 \Phi(R,\phi,t) = \Phi_0(R)+\Phi_1(R,\phi,t),
\end{equation}
where
\begin{equation}
 \Phi_0 = \Phi_{\rm b}+\Phi_{\rm d}+\Phi_{\rm h}+\Phi_{\rm spl},
\end{equation}
is the axisymmetric part of the potential. The square of the circular velocity  $v_{\rm c}$ at radius $R$ is
\begin{equation}
 v_{\rm c}^2(R) = R\,{\rm d}\Phi_0/{\rm d}R.
\end{equation}
The compact ($\Phi_{\rm b}$), extended ($\Phi_{\rm d}$), and halo ($\Phi_{\rm h}$) terms provide a smooth circular velocity curve. Four local spline functions (corresponding to the term $\Phi_{\rm spl}$) permit departures from that curve. The planar Cepheid data constrain the sum of the planar forces due to this potential. I do not infer a unique three-dimensional mass decomposition.

I define the components of the potential directly through their contributions to the squared circular speed. Define the Plummer and halo curve shapes as
\begin{equation}
 P(R;c) = \frac{R^2}{(R^2+c^2)^{3/2}},
\end{equation}
and 
\begin{equation}
 H(R) = \frac{R^2}{R^2+c_{\rm h}^2}
 [1+(R/R_{\rm t})^2]^{-\delta_{\rm h}/2}.
\end{equation}
The compact and extended components have a Plummer form in the plane, with scales $c_{\rm b}$ and $c_{\rm d}$ respectively. The halo component has core scale $c_{\rm h}$ and turnover radius $R_{\rm t}$. Beyond both scales its speed varies as $R^{-\delta_{\rm h}/2}$, allowing the flat and Keplerian limits. Define the weights
\begin{equation}
 (w_{\rm b},w_{\rm d},w_{\rm h})=
 (f_{\rm b},(1-f_{\rm b})f_{\rm d},(1-f_{\rm b})(1-f_{\rm d})),
\end{equation}
as the fractions of the smooth contribution to $v_{\rm c}^2$ at $R_0$. With $P_j(R)=P(R;c_j)$ for $j={\rm b,d}$, the dimensionless total shape function and normalisation are
\begin{equation}
\begin{split}
 F(R)&=\sum_{j={\rm b,d}} w_j\frac{P_j(R)}{P_j(R_0)}
 +w_{\rm h}\frac{H(R)}{H(R_0)}\\
 &\quad+\frac{S}{v_0^2}\sum_{j=1}^4 a_j B_j(R),
\end{split}
\end{equation}
\begin{equation}
 C = \frac{v_0^2}{F(R_0)},\qquad v_{\rm c}^2(R)=C F(R).
 \label{eq:vc}
\end{equation}
Here $v_0=v_{\rm c}(R_0)$ and $S=6900\,{\rm km^2\,s^{-2}}$.

Each dimensionless $a_j$ scales a cubic B-spline of unit peak centred at $r_j=10.5$, 13, 16 or 19 kpc. Each basis function vanishes for $|\ln(R/r_j)|\geq0.24$. Neighbouring functions overlap, so $a_j$ is not a measurement of $\vc(r_j)$. Appendix~\ref{app:basis} gives the knots and potentials. I test the dependence on the two inner centres in Appendix~\ref{app:centres}.

\subsection{Unperturbed stellar distribution}
I model prograde disc stars with a planar distribution function (DF) of the form introduced by \citet{shu69}. 

I define the circular and epicyclic frequencies, $\Omega$ and $\kappa$, as
\begin{equation}
 \Omega=\vc/R,\qquad
 \kappa^2=4\Omega^2+R\,{\rm d}\Omega^2/{\rm d}R .
\end{equation}
For each combination of parameters of the axisymmetric potential $\Phi_0$, I compute $\vc^2$ and $\kappa^2$ on a logarithmic grid of 6145 points from $10^{-4}$ to $10^5$ kpc. 
The specific angular momentum $L$ of a star is
\begin{equation}
 L=R v_\phi.
\end{equation}
The angular momentum of a circular orbit,
\begin{equation}
L_{\rm c}(R)=R\,v_{\rm c}(R),
\end{equation}
is strictly increasing for the models I retain. In fact, to constrain the amplitude of the spline corrections, I require $\vc^2>0$ and $\kappa^2>0$ across the grid, and $\,{\rm d}L_{\rm c}^2/{\rm d}R=R^3\kappa^2$.
Consequently, each prograde angular momentum $L$ corresponds
to a unique guiding radius $R_{\rm g}$, defined implicitly by
\begin{equation}
L=L_{\rm c}(R_{\rm g}).
\end{equation}
I determine $R_{\rm g}$ numerically by evaluating
$L_{\rm c}(R)$ on the logarithmically spaced radial grid from above,
and interpolating the inverse relation
$R_{\rm g}=L_{\rm c}^{-1}(L)$.

The energy above the circular orbit at angular momentum $L$ (or guiding radius $R_{\rm g}$) is
\begin{equation}
 \Delta E=\Phi_0(R)-\Phi_0(R_{\rm g})
 +\tfrac12[v_R^2+v_\phi^2-\vc^2(R_{\rm g})].
\end{equation}
To compute the potential difference,
I exploit the relation
\begin{equation}
\frac{{\rm d}\Phi_0}{{\rm d}\ln R}=v_{\rm c}^2(R),
\end{equation}
which gives
\begin{equation}
\Phi_0(R)-\Phi_0(R_{\rm g})=
\int_{\ln R_{\rm g}}^{\ln R}
v_{\rm c}^2(R')\,{\rm d}\ln R'.
\end{equation}
The integral is computed
numerically on the same logarithmic radial grid using
the cumulative trapezoidal rule. I then evaluate the
potential at arbitrary radii using cubic Hermite
interpolation, taking advantage of the known derivative
of the potential with respect to $\ln R$. The guiding-centre weight and radial velocity dispersion are
\begin{equation}
 F_{\rm g}=e^{-(R_{\rm g}-R_0)/h_R},\qquad
 \sigma_{\rm g}=\sigma_0 e^{-(R_{\rm g}-R_0)/h_\sigma}.
\end{equation}
With $\gamma_{\rm g}=2\Omega(R_{\rm g})/\kappa(R_{\rm g})$, the Shu DF, up to a constant factor, is
\begin{equation}
 f_0=\mathbf{1}_{L>0}\frac{\gamma_{\rm g}F_{\rm g}}{\sigma_{\rm g}^2}
 \exp(-\Delta E/\sigma_{\rm g}^2).
\end{equation}
Since my aim is to constrain the Galactic potential
from the stellar kinematics, I model the conditional
velocity distribution at a given position.
This approach avoids the need to explicitly model
the spatial selection function of the Cepheid sample.
Indeed, provided that the probability of including a star
in the sample is independent of its velocity at fixed
position, the selection function cancels out when
conditioning on position.
To do so, at each position I divide the DF by the surface density of the tracer population
predicted by the DF, i.e. $Z_0(R)=\int f_0\,{\rm d}v_R\,{\rm d}v_\phi$. Integrating the Gaussian in $v_R$ and changing variables from $v_\phi$ to $\ln R_{\rm g}$ gives
\begin{equation}
 Z_0=\sqrt{2\pi}\int
 \frac{2F_{\rm g}L}{R\gamma_{\rm g}\sigma_{\rm g}}
 \exp[-\Delta E(v_R=0)/\sigma_{\rm g}^2]\,{\rm d}\ln R_{\rm g}.
\end{equation}
I use 18 Gauss--Legendre nodes on each of eight subintervals spanning $-5<\ln(R_{\rm g}/R)<3$ and interpolate $\ln Z_0$ on 480 radial nodes. The scale $h_R$ influences the relative contribution of neighbouring guiding centres. It is distinct from the scale length of the Galactic mass distribution.

To account for outliers, I allow a fraction of stars $f_{\rm out}$ to belong to a broad component with independent Gaussian velocities. With all speeds in km\,s$^{-1}$ and $q$ a dimensionless width,
\begin{equation}
 p_{\rm out}=\mathcal N(v_R;0,(120q)^2)
 \mathcal N(v_\phi;v_{\rm out},(150q)^2).
\end{equation}
The resulting conditional velocity pdf is 
\begin{equation}
 p_v(\vec v\mid R,\phi,\theta)=(1-f_{\rm out})f_0/Z_0+f_{\rm out}p_{\rm out}.
\end{equation}
The mixture accommodates large residuals without a hard velocity cut.

\subsection{Convolution with observational errors}\label{sec:errors}

I denote measured quantities by hats and project the two Gaia proper motions onto Galactic longitude, propagating their covariance with each other and with parallax (Appendix~\ref{app:astrometry}). The marginal parallax likelihood already enters $q_i(s)$. At each trial distance I therefore use the conditional proper-motion distribution. If $\sigma_\mu$ is the uncertainty on $\hat\mu$ and $C_{\mu\varpi}$ its covariance with $\hat\varpi$, the Gaussian kernel in true $\mu$ has mean and variance
\begin{equation}
 m_\mu(s) = \hat\mu-\frac{C_{\mu\varpi}}{\sigma_\varpi^2}(\hat\varpi-1/s),
\end{equation}
\begin{equation}
 S_\mu^2 = \sigma_\mu^2-C_{\mu\varpi}^2/\sigma_\varpi^2 .
\end{equation}
The centre changes with $s$ while the variance is fixed for each star. I assume independent Gaussian RV errors of width $\sigma_u$. The resulting measurement kernel for a star with an RV is
\begin{equation}
 W_i = \mathcal N(\mu;m_\mu(s),S_\mu^2)
       \mathcal N(u;\hat u,\sigma_u^2).
\end{equation}
The likelihood for an individual star is
\begin{equation}
 \mathcal L_i(\theta) = \int q_i(s)W_i\,\mathcal J\,p_v(\vec v\mid R,\phi,\theta)
 \,{\rm d}s\,{\rm d}\mu\,{\rm d}u.
\end{equation}
The integrals can be computed numerically with Monte Carlo sampling. If $N_s$ is the number of samples, the approximate likelihood becomes
\begin{equation}
 \widehat{\mathcal L}_i(\theta) = \frac{1}{N_s}\sum_{k=1}^{N_s}
 \mathcal J_{ik}\,p_v(\vec v_{ik}\mid R_{ik},\phi_{ik},\theta).
 \label{eq:MC}
\end{equation}
 For the $s$ samples, I numerically invert the cumulative distribution in $\ln s$ using a randomly shifted base-two van der Corput sequence for each star, then draw $\mu,u$ from $W_i$. I reuse the same $N_s=64$ draws throughout the fits and recompute $R,\phi,v_R,v_\phi$ at each $\theta$.

\subsection{Priors and posterior sampling}\label{sec:priors}
In the reference fit I use the GRAVITY distance $R_0=8.275\pm0.0342$ kpc \citep{gravity21} and the longitudinal proper motion of Sgr~A*, $-6.411\pm0.008\,{\rm mas\,yr^{-1}}$ \citep{reid20}, as independent Gaussian constraints. Assuming Sgr~A* is stationary, I write
\begin{equation}
 V_{\phi,\odot}=KR_0(6.411+0.008\eta),
\end{equation}
where $\eta$ is the standardised offset in the magnitude of the proper motion. I repeat the fit with uniform priors on $R_0$ and $V_{\phi,\odot}$, removing both external constraints.

In both fits I apply the bounds in Table~\ref{tab:parameters}, Gaussian priors on the compact mass and the two baryonic scales, and a penalty on large spline coefficients and their second differences. Appendix~\ref{app:priors} gives the prior densities and their motivation.

I sample the two axisymmetric posteriors with 64 walkers in \texttt{emcee} \citep{foreman13}. I mix stretch and differential evolution moves with probabilities 0.35 and 0.65. Appendix~\ref{app:sampling} gives the chain lengths and numerical checks. Throughout, I quote posterior medians and the 16th and 84th percentiles unless stated otherwise.
\begin{table}
\caption{Axisymmetric fits with fixed spline centres.}
\label{tab:parameters}
\centering\small\setlength{\tabcolsep}{3pt}
\begin{tabular}{lccc}
\hline\hline
Parameter & Limits & External & Uniform\\
\hline
$v_0$ & $[170,320]$ & $230.8_{-1.0}^{+1.2}$ & $226.1_{-1.1}^{+1.3}$ \\
$h_R$ & $[1.5,10]$ & $4.71_{-2.45}^{+3.44}$ & $4.99_{-2.65}^{+3.39}$ \\
$h_\sigma$ & $[8,160]$ & $27.39_{-3.10}^{+4.05}$ & $29.42_{-3.49}^{+4.62}$ \\
$\sigma_0$ & $[6,45]$ & $16.76_{-0.30}^{+0.30}$ & $16.63_{-0.28}^{+0.29}$ \\
$f_{\rm out}$ & $[0.001,0.2]$ & $0.032_{-0.005}^{+0.006}$ & $0.030_{-0.005}^{+0.006}$ \\
$U_\odot$ & $[-10,30]$ & $9.51_{-0.34}^{+0.34}$ & $9.64_{-0.33}^{+0.34}$ \\
$R_0$ & $[7.5,9]$ & $8.076_{-0.024}^{+0.024}$ & $7.859_{-0.047}^{+0.047}$ \\
$\eta$ & $[-12,12]$ & $-1.88_{-0.90}^{+0.91}$ & --- \\
$f_{\rm b}$ & $[0.005,0.35]$ & $0.036_{-0.016}^{+0.017}$ & $0.036_{-0.016}^{+0.017}$ \\
$f_{\rm d}$ & $[0.02,0.98]$ & $0.891_{-0.019}^{+0.015}$ & $0.902_{-0.016}^{+0.014}$ \\
$c_{\rm b}$ & $[0.3,0.8]$ & $0.53_{-0.13}^{+0.13}$ & $0.52_{-0.12}^{+0.13}$ \\
$c_{\rm d}$ & $[2.5,6]$ & $4.71_{-0.15}^{+0.15}$ & $4.60_{-0.14}^{+0.15}$ \\
$c_{\rm h}$ & $[0.5,30]$ & $25.6_{-4.7}^{+3.1}$ & $26.3_{-4.5}^{+2.7}$ \\
$R_{\rm t}$ & $[5,100]$ & $61.0_{-30.7}^{+26.7}$ & $62.5_{-30.1}^{+25.8}$ \\
$\delta_{\rm h}$ & $[0,1]$ & $0.44_{-0.31}^{+0.36}$ & $0.43_{-0.31}^{+0.37}$ \\
$v_{\rm out}$ & $[80,320]$ & $216.0_{-10.1}^{+10.2}$ & $216.4_{-10.8}^{+10.7}$ \\
$q$ & $[0.4,2]$ & $0.500_{-0.041}^{+0.047}$ & $0.513_{-0.042}^{+0.049}$ \\
$a_1$ & $[-1,1]$ & $-0.30_{-0.09}^{+0.08}$ & $-0.17_{-0.09}^{+0.09}$ \\
$a_2$ & $[-1,1]$ & $0.44_{-0.13}^{+0.13}$ & $0.58_{-0.13}^{+0.14}$ \\
$a_3$ & $[-1,1]$ & $0.09_{-0.19}^{+0.19}$ & $0.22_{-0.20}^{+0.20}$ \\
$a_4$ & $[-1,1]$ & $-0.37_{-0.29}^{+0.31}$ & $-0.12_{-0.34}^{+0.35}$ \\
$V_{\phi,\odot}$ & $[180,320]$ & $244.8_{-0.7}^{+0.7}$ & $239.4_{-1.0}^{+1.0}$ \\
\hline
\end{tabular}
\tablefoot{Lengths are in kpc and velocities in km\,s$^{-1}$. The $R_0$ limits shown apply to the external fit. The uniform fit uses $[6,10]$ kpc and replaces $\eta$ with $V_{\phi,\odot}$. The last row is derived for the external fit and its limits apply only to the uniform fit.}
\end{table}

\subsection{Streaming from backward orbit integrations}\label{sec:backward}
A concentration of Cepheids on one side of a spiral arm could give a biased estimate of the mean rotation of an entire ring. To test how much of the inferred radial structure could arise in this way, I let a rotating bar and spiral arms perturb the Shu DF. I refit the background potential, the DF, the outlier component and the Solar frame together with the perturbations. Throughout this comparison $\vc$ refers to the circular speed in $\Phi_0$.

Following \citet{khalil25}, I introduce the perturbations gradually. I fix the present bar angle to $27^\circ$ from the Sun--centre line towards positive longitudes \citep{wegg13}. I first adopt $\Omega_{\rm bar}=37\kms\,{\rm kpc}^{-1}$ and then fit it independently of the spiral speeds. The reference spiral contains two independently rotating modes, $m=2$ and $4$. I also test the addition of $m=3$ at fixed bar speed. Appendix~\ref{app:orbits} specifies the forces and growth times.

For each trial position $\vec x$ and velocity $\vec v$ today I integrate the orbit backwards until all perturbations vanish at $-T$  \citep{vauterin97,dehnen00}. I evaluate the initial energy $E_{-T}$ in $\Phi_0$ and the angular momentum $L_{z,-T}$ at that point. Conservation of phase-space density along the orbit gives
\begin{equation}
 f(\vec x,\vec v,0)=f_0(E_{-T},L_{z,-T}).
\end{equation}
Two velocities at the same position generally lead to different initial guiding radii and thus receive different weights. I normalise the resulting distribution at the present position,
\begin{equation}
 p(\vec v\mid\vec x)=
 \frac{f(\vec x,\vec v,0)}{\int f(\vec x,\vec v',0)\,{\rm d}^2v'} .
 \label{eq:backnorm}
\end{equation}
I use this pdf for the disc in the same error convolution as in the axisymmetric fit. The integration time constructs the response of a cold collisionless population and is common to all stars at a given trial potential. It can exceed the ages of individual Cepheids. This calculation therefore tests the sensitivity of the rotation curve to streaming under an assumed growth history. It cannot reconstruct the conditions under which the Cepheids formed.

\section{Results}\label{sec:results}
\subsection{The Solar reference frame}\label{sec:solar_frame}

Before turning to the rotation curve, I consider how well the Cepheids themselves constrain the motion of the Sun. For this purpose I compare the two axisymmetric fits in Table~\ref{tab:parameters}, which differ only in the priors on the Solar parameters.

With the GRAVITY and Sgr~A* constraints I obtain $R_0=8.076\pm0.024$ kpc and $V_{\phi,\odot}=244.85\pm0.70\kms$. Of this azimuthal speed, $v_0=230.8^{+1.2}_{-1.0}\kms$ corresponds to circular motion at the Sun, leaving a peculiar velocity in the direction of rotation of
\begin{equation}
 V_\odot=V_{\phi,\odot}-v_0=14.08^{+0.74}_{-1.04}\kms .
\end{equation}
Towards the Galactic centre I find $U_\odot=9.51\pm0.34\kms$.

A surprising feature of this fit is how far the Cepheid kinematics pull $R_0$ away from the geometric distance. The posterior median lies 0.199 kpc below the GRAVITY measurement, or 5.8 times the width of the prior. Since the fit already includes this measurement, the offset cannot be interpreted as the significance of a difference between independent estimates. The corresponding reflex motion of Sgr~A* is $-6.396\pm0.007\,{\rm mas\,yr^{-1}}$ ($\eta=-1.88$).

Removing both constraints brings the Sun closer still, to $7.859\pm0.047$ kpc. Yet the predicted reflex motion, $-6.427^{+0.023}_{-0.022}\,{\rm mas\,yr^{-1}}$, agrees with \citet{reid20}. The reason is that $V_{\phi,\odot}$ falls almost in proportion to $R_0$, reaching $239.43^{+0.97}_{-0.95}\kms$. The circular speed also falls, to $226.1^{+1.3}_{-1.1}\kms$, so that the peculiar motion changes little. I find $V_\odot=13.39^{+0.69}_{-1.04}\kms$ and $U_\odot=9.64\pm0.33\kms$.

\subsection{The axisymmetric rotation curve}\label{sec:axisymmetric_rc}
\begin{figure*}
\centering\includegraphics[width=.80\textwidth]{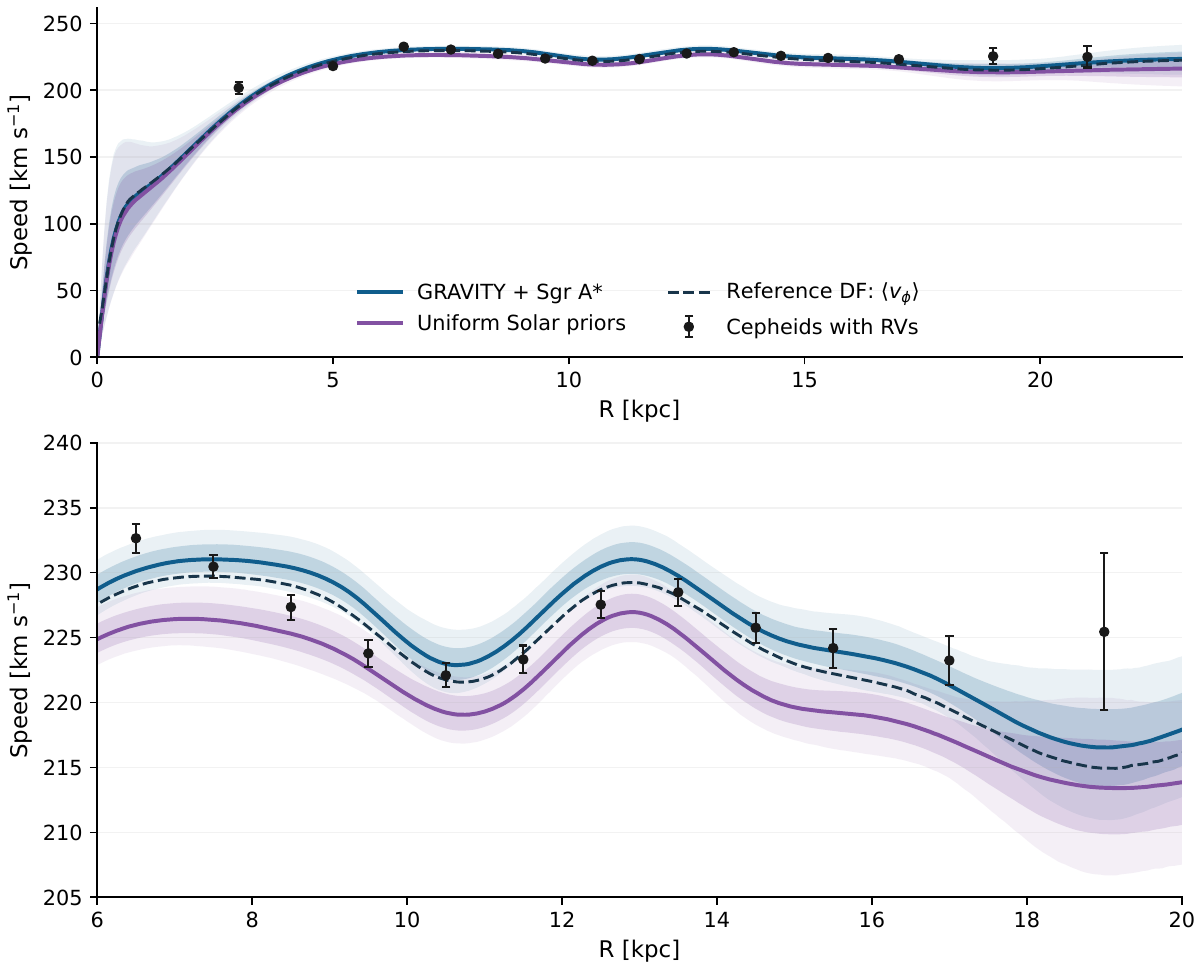}
\caption{Axisymmetric circular speed with external and uniform Solar priors. Shading encloses the 68 and 95 per cent pointwise intervals. The dashed curve gives the reference Shu mean rotation. Points show disc-weighted means of Cepheids with RVs in a common frame, with 68 per cent bootstrap intervals. The lower panel enlarges the well-sampled disc.}
\label{fig:curves}
\end{figure*}
How much of this change in the local circular speed carries over to the rest of the disc? Figure~\ref{fig:curves} shows both posterior curves, together with the mean rotation of the Cepheids. The dashed line gives the mean azimuthal velocity predicted by the reference Shu DF,
\begin{equation}
 \langle v_\phi\rangle_0(R)=Z_0^{-1}(R)\int v_\phi f_0\,{\rm d}v_R\,{\rm d}v_\phi .
\end{equation}
The two speeds are so close that the dashed line is difficult to distinguish from the circular velocity curve over much of the disc. This is a consequence of the small velocity dispersion of the Cepheids.

To show the observed means on the same plot, I adopt a single Solar frame, that of the reference axisymmetric MAP. I weight each star by its probability of belonging to the disc,
\begin{equation}
 w_i=\frac{(1-f_{\rm out})\mathcal L_{{\rm d},i}}
 {(1-f_{\rm out})\mathcal L_{{\rm d},i}+f_{\rm out}\mathcal L_{{\rm out},i}},
\end{equation}
where both component likelihoods include the measurement errors. I assign each of 256 realisations of the star to the bin containing its radius, with weight $w_i/256$. A star near a bin boundary can thus contribute to both bins, with the appropriate $v_\phi$ in each. I divide the weighted velocity sum by the total weight in the bin (Appendix~\ref{app:sampling}).

\begin{table}
\caption{Circular velocities and radial contrasts inferred
from the two axisymmetric models.}
\label{tab:vc}
\centering
\small
\setlength{\tabcolsep}{6pt}
\begin{tabular}{lcc}
\hline\hline
Quantity & External priors & Uniform priors\\
\hline
$v_{\rm c}(8)$
& $230.9^{+1.2}_{-1.0}$
& $226.0^{+1.3}_{-1.1}$\\
$v_{\rm c}(10.5)$
& $223.0^{+1.3}_{-1.2}$
& $219.2^{+1.5}_{-1.2}$\\
$v_{\rm c}(13)$
& $231.0^{+1.3}_{-1.1}$
& $226.9^{+1.4}_{-1.2}$\\
$v_{\rm c}(16)$
& $223.5^{+1.5}_{-1.4}$
& $218.9^{+1.7}_{-1.5}$\\
$v_{\rm c}(19)$
& $216.5^{+2.9}_{-3.0}$
& $213.4^{+3.7}_{-3.6}$\\
$v_{\rm c}(20)$
& $217.9^{+2.8}_{-2.8}$
& $213.9^{+3.2}_{-3.3}$\\
$v_{\rm c}(22)$
& $222.5^{+4.8}_{-5.1}$
& $215.7^{+5.3}_{-5.6}$\\
\hline
$\Delta v_{\rm rise}$
& $8.0^{+1.1}_{-1.1}$
& $7.7^{+1.1}_{-1.0}$\\
$\Delta v_{\rm decline}$
& $14.6^{+2.8}_{-2.9}$
& $13.5^{+3.5}_{-3.4}$\\
$\beta_{13,19}$
& $-0.172^{+0.036}_{-0.034}$
& $-0.162^{+0.042}_{-0.043}$\\
\hline
\end{tabular}
\tablefoot{
Galactocentric radii are expressed in kpc and
velocities in $\rm km\,s^{-1}$.
The logarithmic slope $\beta_{13,19}$ is dimensionless.
The external priors correspond to the GRAVITY
measurement of $R_0$ and the reflex motion of Sgr~A*.
I define $\Delta v_{\rm rise}=v_{\rm c}(13)-v_{\rm c}(10.5)$
and $\Delta v_{\rm decline}=v_{\rm c}(13)-v_{\rm c}(19)$.
I compute all derived quantities separately for each
posterior sample, preserving the covariance between
circular velocities at different radii.
Quoted values correspond to the posterior medians
and the 16th and 84th percentiles.
}
\end{table}

Since the two fits place the Sun at different radii, I compare them at a common radius of 8 kpc. Here the median circular speeds differ by $4.9\kms$, almost as much as the two estimates of $V_{\phi,\odot}$. By 19 kpc the difference has narrowed to $3.1\kms$.

Despite their different normalisations, the two axisymmetric solutions exhibit a remarkably similar radial structure (Table~\ref{tab:vc}). In the reference fit $\vc$ has almost the same value at 13 kpc as at the Sun. In between, however, it passes through a minimum near 10.5 kpc. From there to 13 kpc I find a rise of $8.0\pm1.1\kms$, compared with $7.7^{+1.1}_{-1.0}\kms$ with uniform priors. Over the next 6 kpc the speed falls by $14.6^{+2.8}_{-2.9}$ and $13.5^{+3.5}_{-3.4}\kms$, respectively.

The effective logarithmic slope over this interval,
\begin{equation}
 \beta_{13,19}=\frac{\ln[\vc(19\,{\rm kpc})/\vc(13\,{\rm kpc})]}{\ln(19/13)},
\end{equation}
is $-0.172^{+0.036}_{-0.034}$ and $-0.162^{+0.042}_{-0.043}$, respectively. Both slopes are considerably shallower than the Keplerian value of $-1/2$. The inner endpoint is a local maximum, so these numbers include the effect of the rise near 13 kpc.

Beyond 19 kpc both median curves turn upwards. The observed mean rotation remains almost unchanged at $225.4^{+6.1}_{-6.0}\kms$ and $225.0^{+7.9}_{-8.0}\kms$ in the 18--20 and 20--22 kpc bins. Allowing for distance uncertainties, these bins contain about 14 and four stars before membership weighting. I return to what we can infer from these outermost Cepheids in Sect.~\ref{sec:discussion}.

\subsection{The effect of non-axisymmetric perturbations}
\label{sec:nonaxis_results}

The rise in circular speed near 13 kpc is of the same order as the coherent motions one might expect in a disc with spiral arms. If the Cepheids happen to trace a region where stars rotate faster than the azimuthal mean, how much of this rise would I still infer once I allowed for streaming?

I address this question with the backward integrations described in Sect.~\ref{sec:backward}. I keep the same 1893 stars and the GRAVITY and Sgr~A* priors throughout. Crucially, I refit the axisymmetric potential, the DF and the Solar frame together with the perturbations. The background radial force is thus free to change wherever the bar and spiral arms can account for part of the observed motion. I compare local MAP solutions throughout this section, including for the axisymmetric reference.

\begin{table}
\caption{Backward integration fits to the 1893 Cepheids.}\label{tab:orbits}
\centering\small
\begin{tabular}{lrrrr}\hline\hline
Model & $k$ & $\Delta\ln\mathcal L$ & $\Delta B$ & $D$\\\hline
Axisymmetric & 21 & 0 & 0 & 15.07\\
Fixed, $2+4$ & 30 & 61.2 & $-54.5$ & 13.77\\
Free, $2+4$ & 31 & 68.3 & $-61.1$ & 13.74\\
Fixed, $2+3+4$ & 34 & 68.6 & $-39.2$ & 13.37\\\hline
\end{tabular}
\tablefoot{Fixed and free refer to the bar speed. Numbers identify the spiral modes. Differences are relative to the axisymmetric MAP. $D$ is the drop in circular speed from 13 to 19 kpc in km\,s$^{-1}$.}
\end{table}

\begin{figure*}
\centering\includegraphics[width=.9\textwidth]{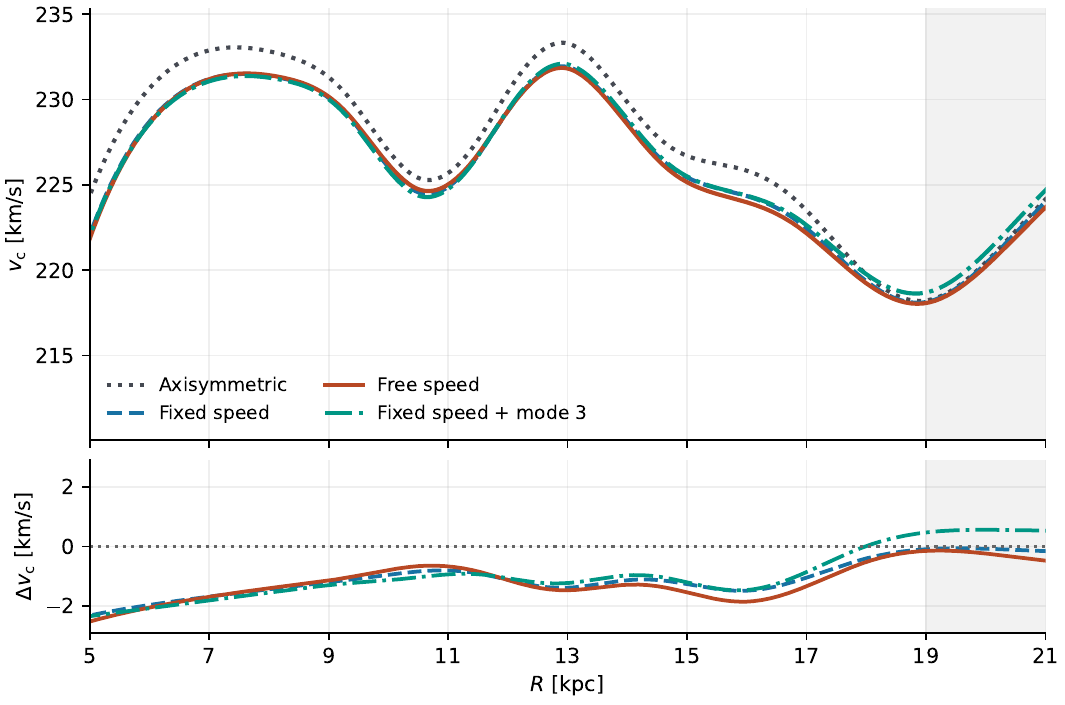}
\caption{Circular speed of the axisymmetric background at each MAP (top) and difference from the axisymmetric fit (bottom). The two free spiral modes have $m=2$ and 4 unless indicated otherwise. The shaded region marks the sparsely sampled disc beyond 19 kpc.}\label{fig:orbitcurves}
\end{figure*}

Perhaps the most striking feature of Fig.~\ref{fig:orbitcurves} is how little the inferred circular velocity curve changes. For the bar and the two spiral modes $m=2$ and 4, the difference from the axisymmetric fit remains below $3\kms$ throughout $5<R<19$ kpc. The minimum near 10.5 kpc survives, as does the subsequent rise. Its amplitude decreases from $7.9\kms$ to $7.3\kms$ when I fix the bar pattern speed at $37\kms\,{\rm kpc}^{-1}$ \citep{khalil25} and to $7.1\kms$ when I allow it to vary. In both cases I fit the bar amplitude and hold its orientation at $27^\circ$ \citep{wegg13}.

The lower panel shows why the decline beyond 13 kpc becomes slightly shallower. At 13 kpc the two perturbed fits lower $\vc$ by about $1.4\kms$, whereas at 19 kpc all three curves agree to within $0.2\kms$. The decline consequently changes from $15.07\kms$ to $13.77$ and $13.74\kms$, respectively. With the bar speed free, $R_0$ increases from 8.075 to 8.102 kpc and $\vc(R_0)$ decreases from 232.77 to $231.37\kms$.

The similarity of these curves is particularly interesting in view of the improvement in the fit to the individual stellar velocities (Table~\ref{tab:orbits}). To assess the gain relative to the number of free parameters $k$, I approximate the Bayesian information criterion by
\begin{equation}
 B=-2\ln\mathcal L(\widehat{\boldsymbol\theta}_{\rm MAP})+k\ln N,
\end{equation}
where $N=1893$. I evaluate the likelihood alone at each MAP, without a separate likelihood maximisation. Even after the penalty for the additional parameters, $B$ decreases by 54.5 and 61.1 relative to the axisymmetric fit. At fixed bar speed a third spiral mode, $m=3$, gains a further 7.4 in log likelihood, too little to justify four more parameters by this criterion.

The freedom to change the bar speed has a much larger effect on the bar itself than on the rotation curve. The preferred bar rotates more slowly, at $\Omega_{\rm bar}=26.93\kms\,{\rm kpc}^{-1}$, and its amplitude increases from $f_{\rm bar}=0.51$ to 0.85. The advantage over the fixed-speed fit is modest by comparison with the gain over axisymmetry. The difference in $B$ between the two bar fits changes from $-6.57$ to $-5.48$ when I halve the integration step and resample the normalisation integral.

The two spirals rotate at nearly the same speed in the fixed-bar-speed fit, $29.69$ and $29.78\kms\,{\rm kpc}^{-1}$ for $m=2$ and 4, respectively. When I free the bar speed, the two-armed pattern slows to $27.78\kms\,{\rm kpc}^{-1}$, while the four-armed pattern remains at $29.63\kms\,{\rm kpc}^{-1}$. Their pitch angles change only from $17.23^\circ$ and $10.42^\circ$ to $17.45^\circ$ and $10.22^\circ$. Given the assumed radial profiles and growth histories, and the possibility of other local maxima, I would be cautious about interpreting these optima as independent measurements of the pattern speeds.

\subsection{Where does the orbit model improve the fit?}
\label{sec:orbitmaps}

\begin{figure*}[t]
\centering
\includegraphics[width=0.90\textwidth,height=0.75\textheight,keepaspectratio]{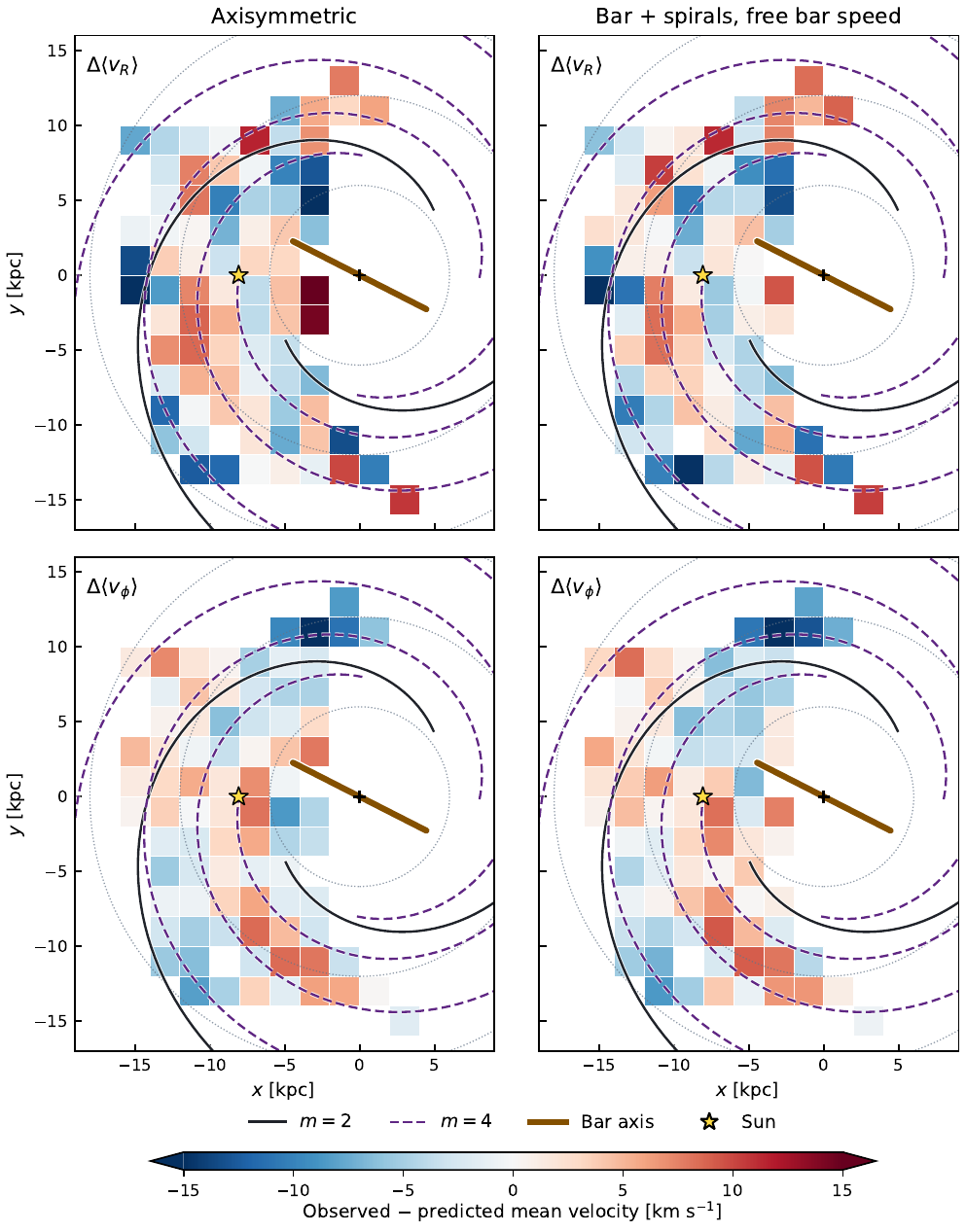}
\caption{Observed minus predicted mean radial (top) and azimuthal (bottom) velocities for the axisymmetric MAP (left) and the free-speed bar with $m=2,4$ spirals (right). The same present-day loci are drawn in both columns for orientation. Solid black and dashed purple curves mark minima of the individual $m=2$ and $m=4$ spiral potentials within their nominal radial windows. The brown segment indicates the bar orientation, with a fiducial half-length of 5 kpc. The star and cross mark the Sun and Galactic centre. Dotted circles have radii of 6, 12 and 18 kpc. Unpopulated or sparsely sampled cells are blank.}
\label{fig:orbitresiduals}
\end{figure*}

The likelihood gives each star a contribution according to where it lies in the local velocity distribution. It is therefore worth asking how much of the improvement is also visible in the mean motions. In Fig.~\ref{fig:orbitresiduals} I subtract the predicted mean velocities from the observed ones, first for the axisymmetric fit and then for the fit with a freely rotating bar and two spiral modes. For the latter, the prediction includes the streaming induced by both perturbations. I use the same disc weights and the same 81 cells with at least five Cepheids each, comprising 1715 stars (Appendix~\ref{app:maps}).

The clearest change is in the upper panels. In the eight cells inside 6 kpc the weighted root mean square of the radial residuals falls from 8.08 to $3.91\kms$. Between 6 and 12 kpc, where most of the Cepheids lie, it hardly changes at all, from 5.37 to $5.36\kms$. Even in the 36 cells between 12 and 19 kpc the reduction is modest, from 6.60 to $6.20\kms$.

In the lower panels, the tendency for the Cepheids to rotate faster than predicted at negative $y$ and more slowly at large positive $y$ persists. Over the whole map the azimuthal residual increases slightly, from 4.47 to $4.70\kms$ in root mean square, while the radial residual decreases from 6.09 to $5.46\kms$. The curves overlaid on the maps mark potential minima. With several rotating patterns present, neither velocity component need change sign along these curves. The improvement in the inner disc thus coexists with coherent motions that the fitted perturbations leave largely unexplained.

\section{Discussion}\label{sec:discussion}
\subsection{How far does the decline extend?}

\begin{figure*}
\centering\includegraphics[width=\textwidth]{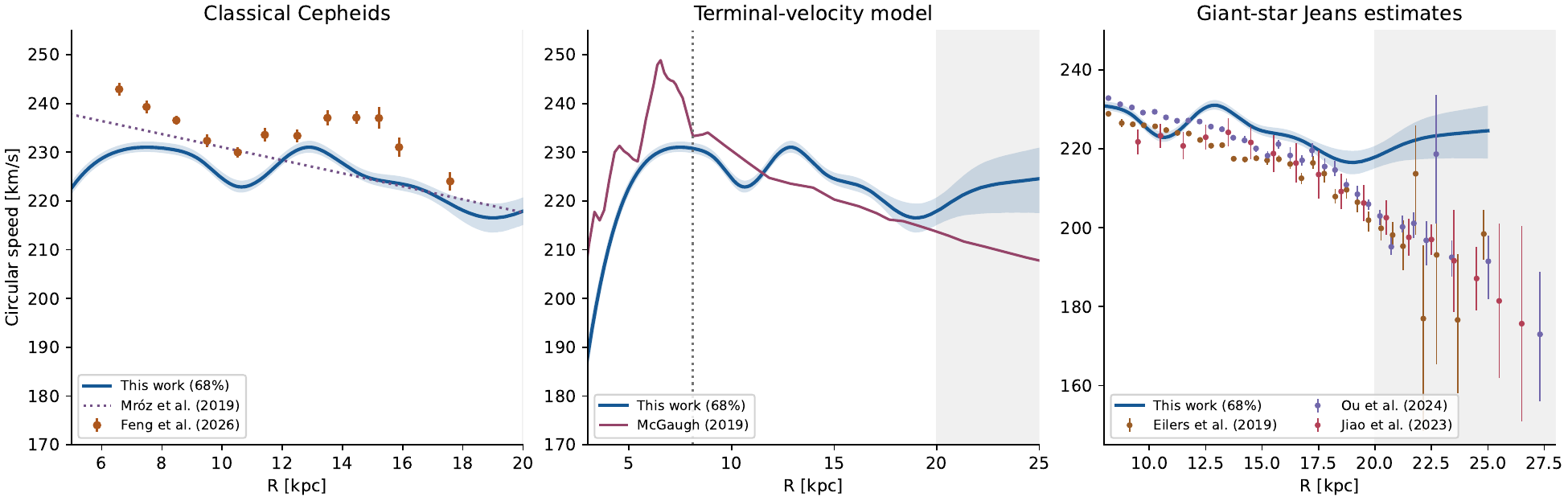}
\caption{The reference axisymmetric curve and its 68 per cent interval compared with Cepheid determinations \citep{mroz19,feng26}, the model of \citet{mcg19}, and Jeans measurements \citep{eilers19,ou24,jiao23}. I retain each study's published Solar frame. I use model 2 of \citet{mroz19}. Grey shading marks radii beyond 20 kpc where the present Cepheid sample is sparse.}
\label{fig:literature}
\end{figure*}

The decline in circular speed beyond 13 kpc is apparent in all three panels of Fig.~\ref{fig:literature}. Where the different tracers tell rather different stories is at either end of this interval. How much of the decline reflects the relatively high circular speed at 13 kpc? And does it continue at the same rate, or even steepen, as we follow the disc beyond 19 kpc?

The first question is particularly well illustrated by the Cepheids themselves (left panel). The linear fit of \citet{mroz19} follows my curve quite closely between 13 and 18 kpc, but gives little indication of the rise that precedes the decline. This rise is remarkably similar in the Gaia DR3 measurements of \citet{feng26} and in my own. Despite their higher overall velocity scale, I find from their tabulated values an increase of $7.1\kms$ between 10.52 and 13.50 kpc, compared with $8.0\pm1.1\kms$ between 10.5 and 13 kpc in my reference fit. Some of the same stars may enter both analyses, and the two distance scales may share calibration uncertainties.

In the middle panel, the most conspicuous feature of the model of \citet{mcg19} is the maximum near 6.5 kpc, where I infer considerably lower speeds. Further out, the two curves come much closer together, although the model declines smoothly through the region where the Cepheids show a rise. The distinction between these two regions is important. Inside the Solar circle the gas terminal velocities constrain the radial force directly under the assumption of circular motion. Outside it, the comparison tests how well the adopted distribution of baryons predicts the outer curve.

The clearest difference at large radii emerges from the comparison with the Jeans analyses of giant stars (right panel). Near the Sun the measurements broadly agree. Beyond about 12 kpc, the giants generally give lower circular speeds \citep{eilers19,ou24,jiao23}. At 19.5 kpc my reference axisymmetric fit gives $216.9\pm2.9\kms$, compared with about $206\kms$ in \citet{jiao23}. Removing the Solar constraints lowers my median to $213.5\kms$. A simple vertical shift of the published curves would be misleading, since the Solar motion projects differently along each line of sight and $R_0$ determines the radius assigned to each star.

What I find particularly interesting is that the difference grows as we follow the curves outwards. At 22 kpc my reference fit gives $222.5^{+4.8}_{-5.1}\kms$, about $25\kms$ above \citet{jiao23} at 22.5 kpc and \citet{ou24} at 22.27 kpc. Even with uniform Solar priors the median is $215.7\kms$. The Cepheids themselves rotate at about $225\kms$ in both the 18--20 and 20--22 kpc bins (Fig.~\ref{fig:curves}). Their small asymmetric drift makes these means particularly informative. For the hotter giants, the correction depends more strongly on the adopted density and velocity dispersion gradients.

I therefore find little indication in the Cepheid velocities that a steep decline sets in at 19 kpc. I am less confident about the apparent upturn in $\vc$. Only ten Cepheids have median radii beyond 19 kpc, four of them beyond 20 kpc. As the contribution of the last spline diminishes, the smooth background increasingly determines the shape of the curve. The data leave much of the interval from 19.5 to 26.5 kpc explored by \citet{jiao23} unsampled.

\subsection{A baryonic overdensity near 12 kpc?}

\begin{figure}
\centering
\includegraphics[width=\columnwidth]{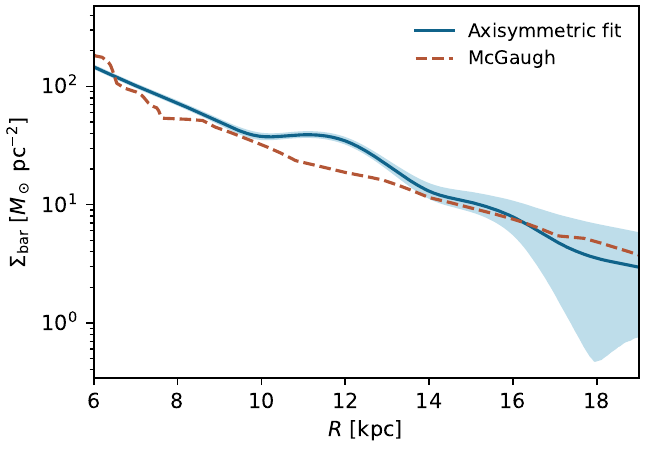}
\caption{Baryonic surface density inferred from
the reference axisymmetric rotation curve using
the radial acceleration relation (solid line),
compared with the baryonic disc model of
\citet{mcg19} (dashed line). The shaded region
encloses the central 68 per cent of the
reconstructions obtained from the posterior
samples of the rotation curve, for the assumptions
described in Appendix~\ref{app:rar}.}
\label{fig:rar}
\end{figure}

If the rise seen in both Cepheid studies reflects a concentration of matter in the disc, where should we look for it? A ring of matter pulls a star just inside the ring outwards and one just outside it inwards. The same concentration can thus depress the circular speed on one side and raise it on the other. This suggests looking between the minimum and the maximum in $\vc$, somewhat inside 13 kpc.

Following \citet{mcg19}, I use the empirical radial acceleration relation (RAR) of \citet{rar16} to infer the contribution of the baryons to the measured radial force. After subtracting the bulge contribution, I reconstruct the surface density of stars and gas assuming an exponential vertical profile with a constant scale height of 300 pc (Appendix~\ref{app:rar}).

The two profiles in Fig.~\ref{fig:rar} differ most between 10 and 14 kpc. At 12 kpc I infer $34.6^{+2.0}_{-1.7}\surf$, almost twice the $18.7\surf$ in the model of \citet{mcg19}. To separate the local feature from the overall density scale, I compare each reconstruction with an exponential joining its values at 10 and 16 kpc. The excess at 12 kpc is then $12.2\pm1.7\surf$, or about 55 per cent. Allowing the two inner spline centres to move reduces it to $8.35^{+2.11}_{-2.00}\surf$, but the excess still peaks at $11.85^{+0.35}_{-0.45}$ kpc (Appendix~\ref{app:centres}). These uncertainties are conditional on the RAR and the assumed disc geometry.

Along the Galactic anticentre direction, the maser measurements of \citet{reid19} place the Perseus and Outer arms at about 10.1 and 12.4 kpc, respectively. In their model the Outer Arm changes pitch at an azimuth of $18^\circ$ and a radius of $12.24\pm0.36$ kpc, where its intrinsic width is $0.65\pm0.16$ kpc. The proximity of the Outer Arm to the inferred excess is suggestive, but it also illustrates a difficulty with this interpretation. An arm can contribute to the radial force through its mass and, at the same time, preferentially populate our sample with stars sharing a common motion. An axisymmetric inversion attributes both effects to the mass distribution. As \citet{feng26} point out, the feature is particularly apparent in young tracers. It would be valuable to establish whether the stellar and gas densities show a comparable excess at other azimuths.

\subsection{What mass do the Cepheids constrain?}

Given the relatively high speeds I find at the edge of the sample, how massive a Galaxy do they imply? Independently of the RAR, I fit the reference curve with a bulge, exponential stellar and gas discs, and a spherical dark halo (Appendix~\ref{app:mass}). With a Navarro--Frenk--White halo \citep{nfw}, I obtain a total mass of $(1.96\pm0.11)\times10^{11}M_\odot$ inside 19 kpc.

To appreciate the extent of the extrapolation involved in estimating the total mass, consider the radius $r_{200}$ within which the mean density is 200 times the critical density. For my median $M_{200}=1.41^{+1.67}_{-0.66}\times10^{12}M_\odot$, this radius is about 230 kpc, more than ten times the distance over which the Cepheids trace the force. Haloes with quite different masses and concentrations can therefore fit the same data.

My estimate agrees with the $(1.30\pm0.30)\times10^{12}M_\odot$ of \citet{mcmillan17}, but its median depends appreciably on the prior. Lowering the upper bound on $M_{200}$ from $5$ to $3\times10^{12}M_\odot$ reduces the median to $1.20\times10^{12}M_\odot$. Adopting an Einasto profile with $\alpha=0.18$ instead gives $1.52\times10^{12}M_\odot$. In either experiment the median mass inside 19 kpc changes by less than one per cent.

\subsection{The Solar frame and limitations}

Perhaps the most puzzling result of this analysis is the persistence of a low $R_0$. Even with the GRAVITY prior centred on 8.275 kpc, I find $8.076\pm0.024$ kpc. Including the bar and spiral arms brings the best fit only to about 8.10 kpc.

A useful parallel comes from the reanalysis of 18 masers by \citet{mcmillan10}. Depending on the rotation curve and the treatment of peculiar motions, they obtained values of $R_0$ between 6.7 and 8.9 kpc. Their two preferred models differed by 1 kpc in $R_0$ and $30\kms$ in $v_0$, while $v_0/R_0$ was much more stable. In my fits it is the total angular speed of the Sun, $V_{\phi,\odot}/R_0$, that changes little when I remove both external constraints.

Those authors also traced much of an apparent offset in line-of-sight velocity to a group of masers in the Perseus arm. Like the masers, the Cepheids cover only part of each annulus (Fig.~\ref{fig:footprint}), so coherent motions need not average out. Changing $R_0$ changes the direction we identify as radial at each star. A fit can thus partly compensate for an inadequately modelled velocity field by moving the centre. The residuals in Fig.~\ref{fig:orbitresiduals} leave room for such a bias, although they do not establish its origin. In particular, I perturb an initially phase-mixed disc, whereas the Cepheids may still retain some of the motion of the gas from which they formed.

The radial acceleration at the Sun offers a separate check on the local force. I obtain $\vc^2(R_0)/R_0=(2.14\pm0.02)\times10^{-10}\,{\rm m\,s^{-2}}$, below the magnitude inferred from the Gaia quasar dipole \citep{klioner26}. Allowing Sgr~A* to move about a displaced dynamical centre improves the Cepheid likelihood but does little to reconcile the two accelerations (Appendix~\ref{app:accel}).

The statistical bands also leave out a possible common error in the distance scale. In the outer disc, where the parallaxes add little information, a fractional distance shift $\epsilon_s$ changes the longitudinal velocity by $\epsilon_s Ks\mu$ before reprojection. Even a 2 per cent shift amounts to $4\kms$ for a transverse speed of $200\kms$. Incomplete sampling of pulsation cycles and binary motion may broaden the RV distribution. The outlier component can accommodate extreme velocities but cannot correct a common offset.

Finally, a star at $s=15$ kpc can lie 1.3 kpc above the Sun and still satisfy $|b|<5^\circ$. I therefore repeated the fits in tilted rings with several warp precession rates (Appendix~\ref{sec:warp}). Relative to a matched flat disc, $\vc$ changes by less than $1\kms$ over 7--22 kpc and $R_0$ by less than 5 pc. The projection of the warp is thus unlikely to explain either the decline or the low $R_0$. Its influence on the in-plane dynamics remains open.

\section{Conclusions}\label{sec:conclusions}

I fitted the in-plane kinematics of 1893 classical Cepheids with Gaia DR4 radial velocities. The main result is that the circular speed varies appreciably within the outer disc even though its values near the Sun and at 13 kpc are nearly identical. In the reference axisymmetric fit it falls to $223.0\kms$ at 10.5 kpc, recovers to $231.0\kms$ at 13 kpc and declines to $216.5\kms$ at 19 kpc. A single slope across the disc would obscure both the minimum and the subsequent rise.

The choice of Solar priors matters most for the absolute scale. Removing the GRAVITY and Sgr~A* constraints lowers the inferred $R_0$ by 0.22 kpc and the circular speed at 8 kpc by $4.9\kms$, yet changes the decline from 13 to 19 kpc by only $1.1\kms$. Allowing the two inner spline centres to move also preserves the rise and fall, although the rise and decline become $6.3\pm1.1\kms$ and $12.8^{+2.9}_{-3.0}\kms$, respectively.

The backward integrations help separate the effect of streaming on individual velocities from its effect on the inferred radial force. Including the bar and spiral arms roughly halves the radial residuals inside 6 kpc, but changes the circular speed by less than $3\kms$ over 5--19 kpc. Coherent residuals remain at larger radii. The preference for a small $R_0$ persists. These comparisons between local posterior maxima test specific growth histories. The uncertainty bands on $\vc$ come from the axisymmetric chains and do not include the full uncertainty in the streaming field.

The rise near 13 kpc has a counterpart in earlier Cepheid measurements. If interpreted through the radial acceleration relation, it implies an excess of baryons near 12 kpc. Mapping the stellar and gas surface densities across the Outer Arm would help distinguish a mass concentration from streaming sampled over a limited range of azimuth.

Finally, the decline between 13 and 19 kpc is considerably shallower than Keplerian. The Cepheids continue to rotate at about $225\kms$ in the two bins spanning 18--22 kpc. With only four stars at median radii beyond 20 kpc, the data cannot establish a second rise or determine the slope over 19--26.5 kpc. More line-of-sight velocities for distant Cepheids, particularly at azimuths poorly represented today, would directly test whether the high rotation speeds persist.

\section*{Data availability}
The Gaia DR4 data are available through the Gaia Archive. I use the photometric distances of \citet{skowron25}. The circular velocity curves in Figs.~\ref{fig:curves} and~\ref{fig:orbitcurves}, including the posterior percentiles of the axisymmetric fits, will be made available electronically at the CDS.

\begin{acknowledgements}
I used data from the European Space Agency mission Gaia, processed by the Gaia Data Processing and Analysis Consortium. I also used the WISE-based Cepheid catalogue of \citet{skowron25} and the Galactic mass model made available by \citet{mcg19}.
\end{acknowledgements}

\appendix
\section{Details of the kinematic inference}\label{app:details}
\subsection{Spline basis and potential}\label{app:basis}
I describe local departures from the smooth rotation curve
using four cubic B-spline basis functions $B_j(R)$, each
multiplied by a dimensionless free parameter $a_j$.
The index $j=1,\ldots,4$ identifies the four basis functions,
whose centres are located at
$
(r_1,r_2,r_3,r_4)=(10.5,13,16,19)\,{\rm kpc}.
$
Each cubic B-spline is defined by five knots equally spaced
in logarithmic radius. I denote by $R_{j,k}$ the radial
position of the $k$-th knot of the $j$-th basis function,
\begin{equation}
R_{j,k}=r_j\exp(kh),
\qquad k\in\{-2,-1,0,1,2\},
\end{equation}
where $h=0.12$ is the adopted spacing in $\ln R$.
The integer $k$ labels the knots relative to the centre
of each basis function. The central knot ($k=0$) coincides
with $r_j$, while the two outermost knots ($k=\pm2$)
define the boundaries of its radial support.
Defining the dimensionless logarithmic distance from
the centre of each basis function as
\begin{equation}
u_j(R)=\frac{|\ln(R/r_j)|}{h},
\end{equation}
I normalise each cubic B-spline to unity at its centre,
such that $B_j(r_j)=1$, and write
\begin{equation}
B_j(R)=
\begin{cases}
1-\dfrac{3}{2}u_j^2+\dfrac{3}{4}u_j^3
& 0\leq u_j<1,\\[6pt]
\dfrac{1}{4}(2-u_j)^3
& 1\leq u_j<2,\\[6pt]
0 & u_j\geq2.
\end{cases}
\end{equation}
This parametrisation allows for local increases and decreases
in the circular speed while preserving the continuity of
the basis functions and their first two derivatives.
The constant spacing in logarithmic radius implies that
the radial extent of each basis function increases with
Galactocentric radius. Since neighbouring basis functions
overlap, the circular speed at each centre $r_j$ depends
on both the smooth background and the contributions of
the neighbouring basis functions. The coefficients $a_j$
therefore parametrise local corrections to the squared
circular speed.

For completeness the corresponding potentials, up to additive constants, are
\begin{equation}
 \Phi_{\rm b}(R) = -\frac{Cw_{\rm b}}{P_{\rm b}(R_0)\sqrt{R^2+c_{\rm b}^2}},
\end{equation}
\begin{equation}
 \Phi_{\rm d}(R) = -\frac{Cw_{\rm d}}{P_{\rm d}(R_0)\sqrt{R^2+c_{\rm d}^2}},
\end{equation}
\begin{equation}
 \Phi_{\rm h}(R) = \frac{Cw_{\rm h}}{H(R_0)}
 \int_{R_0}^{R}H(r)\frac{{\rm d}r}{r},
\end{equation}
\begin{equation}
 \Phi_{\rm spl}(R) = \frac{CS}{v_0^2}\sum_{j=1}^4 a_j
 \int_{R_0}^{R}B_j(r)\frac{{\rm d}r}{r}.
\end{equation}
The last two integrals define the potentials exactly. I evaluate the forces directly and integrate the total $\vc^2$ numerically for the DF. All terms give $v_{\rm c}(0)=0$ in combination, and the spline contribution to the force vanishes beyond $19\exp(0.24)\simeq24.2$ kpc.

\subsection{Astrometric covariances}\label{app:astrometry}
I denote measured quantities by hats.
Gaia provides the two equatorial proper-motion
components $\hat\mu_{\alpha*}$ and $\hat\mu_\delta$,
where $\mu_{\alpha*}=\dot\alpha\cos\delta$.

For the planar dynamical model, I use the proper
motion along Galactic longitude,
$\mu=\dot\ell\cos b$.
I obtain its observed value through the projection
\begin{equation}
\hat\mu
=c_\alpha\hat\mu_{\alpha*}
+c_\delta\hat\mu_\delta,
\end{equation}
where
\begin{equation}
c_\alpha=\boldsymbol e_\ell\cdot\boldsymbol e_\alpha,
\qquad
c_\delta=\boldsymbol e_\ell\cdot\boldsymbol e_\delta.
\end{equation}
Here $\boldsymbol e_\alpha$, $\boldsymbol e_\delta$
and $\boldsymbol e_\ell$ are the local unit vectors
tangent to the celestial sphere in the directions
of increasing right ascension, declination and
Galactic longitude, respectively.

For convenience, I define the row vector
$\vec c=(c_\alpha,c_\delta)$ and the column vector
\begin{equation}
\vec m=
\begin{pmatrix}
\hat\mu_{\alpha*}\\
\hat\mu_\delta
\end{pmatrix},
\end{equation}
such that $\hat\mu=\vec c\,\vec m$.

With the Gaia proper-motion covariance matrix $C_m$ and its covariance vector with parallax $C_{m\varpi}$, it can be shown that
\begin{equation}
 \sigma_\mu^2=\vec c C_m\vec c^{\mathrm T}, \quad
 C_{\mu\varpi} = \vec c C_{m\varpi}.
\end{equation}
Here $\sigma_\mu$ denotes the standard uncertainty on the
proper motion along Galactic longitude, $\mu$,
obtained by propagating the uncertainties and covariance
of the equatorial proper motions. Similarly, $C_{\mu\varpi}$ denotes the covariance between
the measured proper motion along Galactic longitude and
the measured parallax,
\begin{equation}
C_{\mu\varpi} =
c_\alpha\,\mathrm{Cov}(\hat\mu_{\alpha*},\hat\varpi)
+ c_\delta\,\mathrm{Cov}(\hat\mu_\delta,\hat\varpi).
\end{equation}
Each covariance equals the catalogue correlation times both standard errors. I neglect errors in the sky coordinates. By the product rule the joint astrometric likelihood is
\begin{equation}
 p(\hat\varpi,\hat\mu\mid s,\mu)
 =L_\varpi(s)\,p(\hat\mu\mid\hat\varpi,s,\mu).
\end{equation}
The first factor enters Eq.~\eqref{eq:distance}. Completing the square in the joint Gaussian gives the conditional mean and variance in Sect.~\ref{sec:errors}.

\subsection{Solar and structural priors}\label{app:priors}
For the reference fit, I adopt two independent Gaussian
priors based on external measurements of the Galactic
parameters.

From the analysis of the orbit of the star S2 around
Sgr~A*, \citet{gravity21} obtained a Galactocentric
distance of the Sun of
\begin{equation}
R_0=8.275\pm0.009_{\rm stat}
\pm0.033_{\rm sys}\,{\rm kpc}.
\end{equation}
I combine the statistical and systematic uncertainties
in quadrature, obtaining a total uncertainty of
$\sigma_G=0.0342\,{\rm kpc}$.

Using very long baseline interferometry,
\citet{reid20} measured the apparent proper motion
of Sgr~A* along Galactic longitude to be
\begin{equation}
\mu_{\ell*,{\rm Sgr\,A*}}
=-6.411\pm0.008\,{\rm mas\,yr^{-1}}.
\end{equation}
Assuming that Sgr~A* is stationary with respect to the
Galactic centre, I attribute its apparent longitudinal
proper motion entirely to the reflex motion of the Sun.
I therefore define the dimensionless parameter $\eta$
as the standardised offset from the measured magnitude
of this proper motion,
\begin{equation}
\eta =
\frac{|\mu_{\ell*,{\rm Sgr\,A*}}|-6.411}{0.008},
\end{equation}
where proper motions are expressed in
${\rm mas\,yr^{-1}}$.
With motion in mas\,yr$^{-1}$ and $R_0$ in kpc,
\begin{equation}
 \mu_{\ell *,{\rm Sgr\,A*}} = -V_{\phi,\odot}/(K R_0).
\end{equation}
Hence,
\begin{equation}
 V_{\phi,\odot} = K R_0(6.411+0.008\eta).
\end{equation}
The resulting prior is
\begin{equation}
 \pi_{\odot,{\rm ext}}(R_0,\eta) \propto 
 \mathcal N(R_0;8.275,\sigma_G^2)\mathcal N(\eta;0,1),
\end{equation}
with truncation to $7.5\le R_0\le9$ and $|\eta|\le12$. In coordinates $(R_0,V_{\phi,\odot})$ the corresponding pdf includes the Jacobian $1/(0.008 K R_0)$.

In the second axisymmetric run I instead fit the same stars, removing both external constraints and sampling uniformly in $R_0$ and $V_{\phi,\odot}$ on $[6,10]$ kpc and $[180,320]\kms$, respectively. This changes both the information and the prior measure. 

For both choices of the Solar priors, I adopt the same
parametrisation of the Galactic potential and of the
stellar DF. The model parameters and their allowed ranges
are listed in Table~\ref{tab:parameters}. Unless otherwise
specified, I adopt uniform priors within these ranges,
assigning zero probability to parameter values outside
them. In particular, I adopt uniform priors on the radial
scale lengths $h_R$ and $h_\sigma$ of the stellar DF.

I introduce additional Gaussian priors on the mass and
scale radius of the compact component and on the scale
radius of the extended component of the Galactic potential.
These priors help limit the degeneracy between the
different contributions to the circular velocity curve.
For a Plummer potential of mass $M_{\rm b}$ and scale
radius $c_{\rm b}$, the contribution to the squared
circular speed is
\begin{equation}
v_{\rm b}^2(R)=G M_{\rm b} P_{\rm b}(R).
\end{equation}
Since $f_{\rm b}$ specifies the fractional contribution
of the compact component to the squared circular speed
of the smooth model at the Solar radius, I define
\begin{equation}
M_{\rm b,prior}=
\frac{f_{\rm b}v_0^2}{G P_{\rm b}(R_0)}.
\end{equation}
This quantity corresponds to the mass of the compact
component before applying the global normalisation
associated with the spline corrections in
Eq.~\eqref{eq:vc}.

I adopt the following independent Gaussian prior factors,
\begin{equation}
M_{\rm b,prior}\sim
\mathcal N\left(8\times10^9~M_\odot,
(2\times10^9~M_\odot)^2\right),
\end{equation}
\begin{equation}
c_{\rm b}\sim
\mathcal N\left(0.50~{\rm kpc},(0.15~{\rm kpc})^2\right),
\end{equation}
\begin{equation}
c_{\rm d}\sim
\mathcal N\left(3.0~{\rm kpc},(0.5~{\rm kpc})^2\right),
\end{equation}
where the second argument of $\mathcal N$ denotes
the variance. The adopted prior on the mass of the compact component
is motivated by previous Galactic mass models, in
particular that of \citet{mcmillan17}, who adopted a
bulge mass of $(8.9\pm0.89)\times10^9\,M_\odot$.
I adopt a broader prior to account for differences
in the assumed density profiles.
The adopted scale radius of the compact component
is also consistent with the Plummer bulge model
used by \citet{hausammann19}.
To motivate the prior on the scale radius of the
extended component, I consider the Miyamoto--Nagai
disc potential \citep{miyamoto75},
\begin{equation}
\Phi_{\rm d}(R,z)=
-\frac{GM_{\rm d}}
{\sqrt{R^2+(a_{\rm d}+\sqrt{z^2+b_{\rm d}^2})^2}}.
\end{equation}
In the Galactic mid-plane, this potential reduces
to the functional form adopted in this work, with
\begin{equation}
c_{\rm d}=a_{\rm d}+b_{\rm d}.
\end{equation}
For instance, the MWPotential2014 model of
\citet{bovy15} adopts $a_{\rm d}=3.0$ kpc and
$b_{\rm d}=0.28$ kpc, corresponding to an effective
scale radius of $c_{\rm d}=3.28$ kpc.
The adopted Gaussian prior is centred near this
value.
Other Galactic mass models favour larger effective
scale radii \citep{irrgang13,bajkova16}, illustrating
the dependence of this parameter on the adopted
mass decomposition.

Finally, I introduce a regularisation prior on the
four dimensionless spline coefficients $a_j$. The purpose
of this prior is to allow local departures from the smooth
circular velocity curve while limiting the extent to which
the spline corrections can reproduce statistical
fluctuations in the data.
I penalise both the amplitude of the individual
coefficients and their second-order finite differences,
defined as
\begin{equation}
\Delta^2 a_j=a_{j+2}-2a_{j+1}+a_j,
\qquad j=1,2.
\end{equation}
The corresponding prior is
\begin{equation}
\pi_{\rm spl}(\vec a)\propto
\exp\left[
-\frac{1}{2\sigma_a^2}
\left(
\sum_{j=1}^{4}a_j^2+
\sum_{j=1}^{2}(\Delta^2a_j)^2
\right)
\right],
\end{equation}
where I adopt $\sigma_a=0.7$.
For a circular speed of $230\kms$, the adopted amplitude
scale corresponds, to first order, to an individual
peak correction of approximately
\begin{equation}
\delta v_{\rm c}\simeq
\frac{S\sigma_a}{2v_{\rm c}}
\simeq10.5\kms,
\end{equation}
before accounting for the additional regularisation
on the second-order differences and the global
normalisation of the circular velocity curve.
The first term favours small departures from the smooth
background potential, while the second discourages rapid
changes in the sequence of spline coefficients. I adopt the same regularisation strength in all fits,
including those in which I allow the positions of the
spline centres to vary (Appendix~\ref{app:centres}).

\section{Sampling and numerical checks}\label{app:sampling}
I discard the first 2000 steps of each walker. The external and uniform axisymmetric runs last 28\,000 and 26\,000 steps, respectively. Their longest estimated integrated autocorrelation times are 503 and 467 steps, giving about 52 and 51 correlation times after burn-in.
To limit the cost of evaluating profiles, I keep every tenth retained step and then select 6000 walker states at random without replacement per fit. I compute pointwise intervals from these curves. Summaries available for the full chain can differ slightly through Monte Carlo sampling. 

For the mean azimuthal speed of the disc I use 384 posterior states. 

I estimate the uncertainties of the binned stellar means with 2400 bootstrap samples, resampling stars and drawing one of the 256 realisations per star. I display bins with an expected count of at least two stars and a valid mean in at least 68 per cent of the resamples.

\section{The location of the radial feature}\label{app:centres}
\begin{figure}
\includegraphics[width=\columnwidth]{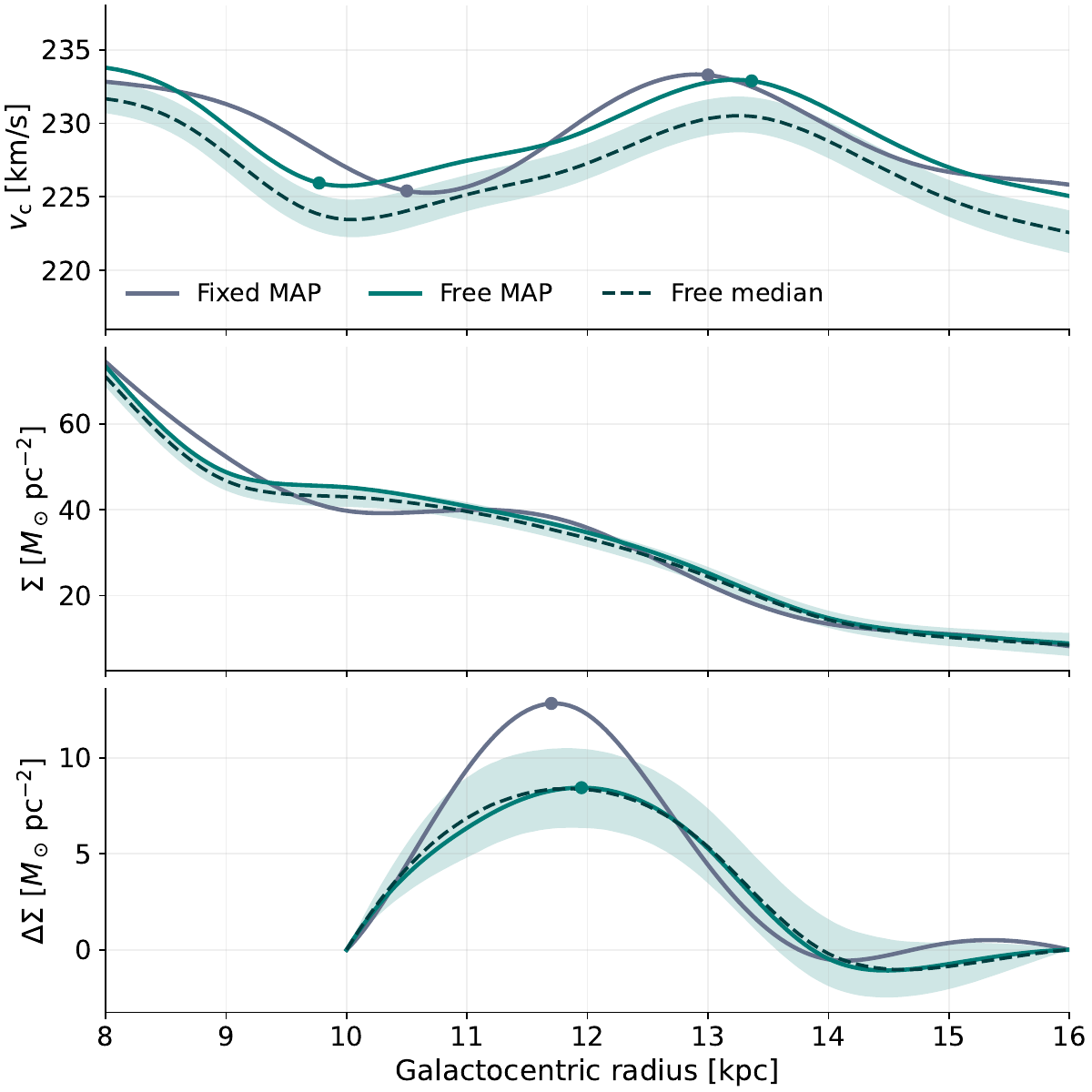}
\caption{Axisymmetric MAPs with fixed and fitted inner spline centres. Top, the circular speed with dots at the two centres. Middle, inferred surface density of stars and gas. Bottom, excess above a local exponential with dots at the excess maxima. Solid lines show MAPs. The dashed line and shading give the median and pointwise 16th--84th percentiles with both inner centres free.}
\label{fig:knots}
\end{figure}
The fixed-centre posterior intervals do not include uncertainty in where the basis functions are placed. I therefore allow $r_1$ and $r_2$ to vary uniformly over $[9,12]$ and $[12,15]$ kpc, respectively, keeping the outer centres at 16 and 19 kpc. I refit all 21 background parameters with the external Solar constraints.

The new MAP places the centres at 9.77 and 13.36 kpc (Fig.~\ref{fig:knots}). The maximum in circular speed moves from 12.91 to 13.22 kpc. The rise between 10.5 and 13 kpc changes from 7.88 to $6.33\kms$, while $R_0$ changes by less than 0.001 kpc. These centres are parameters of overlapping basis functions. Neither directly measures the radius of a mass concentration.

I sampled the 23-parameter posterior with 64 walkers for 25\,000 steps each. After discarding the first 2000 steps per walker, the retained length spans 50.6 times the longest estimated autocorrelation time (455 steps). I obtain
\begin{equation}
 r_1=9.84^{+0.15}_{-0.15}\,{\rm kpc},\qquad
 r_2=13.41^{+0.15}_{-0.13}\,{\rm kpc}.
\end{equation}
The Solar distance remains nearly unchanged at $R_0=8.074\pm0.024$ kpc. I drew 6000 samples at random from each half of the retained chain and evaluated the full curve for each draw. The maximum over 10.5--15.5 kpc lies at $13.26\pm0.14$ kpc. The paired rise from 10.5 to 13 kpc is $6.3^{+1.1}_{-1.1}\kms$ and the decline from 13 to 19 kpc is $12.8^{+2.9}_{-3.0}\kms$. These intervals include uncertainty in the two inner centres at fixed basis width.

Moving only the second centre to 12 or 14 kpc gives rises of 6.61 and $6.23\kms$. Translating all four centres by $-1$ or $+1$ kpc reduces the rise to 0.16 or $1.45\kms$, respectively. These last two fits lose 11.2 and 14.2 in stellar log likelihood at their MAPs relative to the original grid. The data favour a rise within this family of fits, but its amplitude depends on how the basis represents the preceding minimum. Since the choices were explored on the same stars, these differences are descriptive.

In the free-centre inversion the excess peaks at $11.85^{+0.35}_{-0.45}$ kpc and reaches $8.35^{+2.11}_{-2.00}\surf$ at 12 kpc. I define the comparison profile in Appendix~\ref{app:rar}.
\section{Sensitivity to a precessing warp}
\label{sec:warp}
Does projecting the velocities onto a flat disc create the decline beyond 13 kpc? The latitude cut limits $s\sin b$ only at a given distance. At $s=15$ kpc it still permits heights of 1.3 kpc relative to the Sun. I therefore repeated the axisymmetric fit in a set of tilted rings, using the latitude proper motion to reconstruct the vertical velocity.

I describe the warped surface to first order in the inclination $i$ (in radians) by
\begin{equation}
 z_{\rm w}=R\,i(R)\sin[\phi-\phi_{\rm n}-\Omega_{\rm w}t].
\end{equation}
Here $\phi_{\rm n}$ is the present angle of the line of nodes and positive $\Omega_{\rm w}$ denotes prograde precession. I set $i(R)=\alpha\max(R-9\,{\rm kpc},0)$. A robust fit to Cepheid heights between 9 and 19 kpc gives $\alpha=0.539^\circ$ per kpc and $\phi_{\rm n}=7.64^\circ$. Material following this surface has vertical velocity
\begin{equation}
 v_{z,{\rm w}}=v_R\,\partial_R z_{\rm w}
  +(v_\phi/R-\Omega_{\rm w})\,\partial_\phi z_{\rm w}.
\end{equation}
Thus even a stationary warp can produce vertical streaming.

To choose a range of precession rates I used a separate vertical diagnostic with 1166 Cepheids at $9<R<19$ kpc. I held the reference frame fixed at $R_0=8.081$ kpc and $(U_\odot,V_{\phi,\odot},W_\odot)=(9.46,245.0,8.59)\kms$. I averaged a Student density with four degrees of freedom and a fitted scale over 64 draws of the vertical residual per star. Refitting the geometry in 120 stellar bootstrap samples gave a 16th--84th percentile interval of $[4.08,5.66]$ around a full-sample estimate of $4.81\kms\,{\rm kpc}^{-1}$. Allowing the node angle to vary linearly with radius gave $4.45\kms\,{\rm kpc}^{-1}$. A constant free vertical offset reduced the fixed-node estimate to $3.76\kms\,{\rm kpc}^{-1}$. I therefore use the vertical fit to motivate a sensitivity test and impose no precession prior on the main analysis.

For this test I used all 1893 stars with RVs. I retained the same 64 draws per star and sampled the latitude proper motion conditional on the parallax residual and the longitudinal proper motion, using their Gaia covariance. I rotated positions and velocities about the line of nodes into the local ring plane, iterating the radius until the tilt was consistent with the ring radius. Before projecting the velocity I subtracted the vertical motion of the surface at fixed horizontal position,
\begin{equation}
 \partial_t z_{\rm w}=-\Omega_{\rm w} R\,i(R)\cos(\phi-\phi_{\rm n})
\end{equation}
at $t=0$. The rotation already projects the orbital motion along the tilted ring.

I evaluated the Shu mixture on the two in-plane components, with the velocity volume factor $(Ks)^2$ for the two proper motions. I discarded the component normal to the ring. This projected statistic supplies no probability model for the normal velocity. I therefore compare the warped fits with a matched flat control using both proper motions. The main fit uses only the longitudinal motion and RV. In each of the four tests I refitted all 21 axisymmetric parameters with the same wide priors, GRAVITY and Sgr~A* constraints and fixed spline centres at 10.5, 13, 16 and 19 kpc.

\begin{figure}
\centering
\includegraphics[width=\columnwidth]{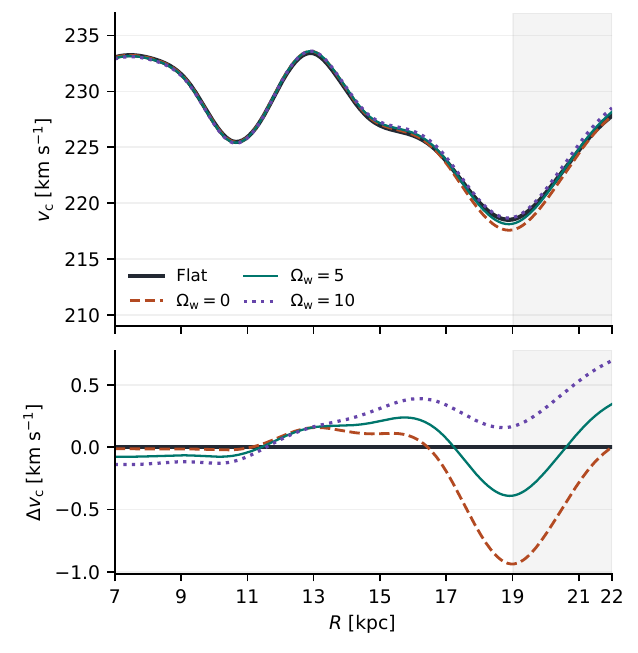}
\caption{Circular speeds at the four projected Shu MAP solutions (top) and differences from the matched flat control (bottom). Precession rates are in $\rm km\,s^{-1}\,kpc^{-1}$. Shading marks radii beyond the last spline centre.}
\label{fig:shuwarp}
\end{figure}

At 19 kpc the flat control gives $218.55\kms$. For $\Omega_{\rm w}=0,5,10\kms\,{\rm kpc}^{-1}$ I obtain 217.61, 218.16 and $218.72\kms$, respectively (Fig.~\ref{fig:shuwarp}). The decline from 13 to 19 kpc ranges from 14.85 to $15.95\kms$ across the four fits. Over 7--22 kpc the largest absolute shift from the control is $0.94\kms$, falling to $0.39\kms$ for the intermediate precession rate. The fitted $R_0$ changes by less than 5 pc. Within this family of warps the projection accounts for little of the decline or the tension with GRAVITY. A change in the gravitational field or the in-plane dynamics of a warped disc remains untested.

\section{The orbit calculation}\label{app:orbits}
\subsection{Perturbing potentials}
I use the bar template of \citet{khalil25}. At full amplitude its potential is
\begin{equation}
 \Phi_{\rm bar}=f_{\rm bar}\sum_{m=2,4,6} \mathcal B_m(R)
 \cos[m(\phi-\Omega_{\rm bar}t-\phi_{\rm bar})].
\end{equation}
For $\xi=R/(12\,{\rm kpc})<1$ I use
\begin{equation}
 \mathcal B_m(R)=\Phi_{\rm K}(R)K_m \xi^{b_m}(1-\xi)^{c_m},
\end{equation}
and $\mathcal B_m=0$ outside. Here $\Phi_{\rm K}$ is the reference axisymmetric potential of their model, with zero at infinity. I use it only to set the bar profile. In order of increasing $m$, the triples $(K_m,b_m,c_m)$ are $(0.25,0.8,4.08)$, $(8.4,3.08,9.7)$ and $(210.41,4.96,15.06)$.

For the spiral pattern with multiplicity $m$ I adopt
\begin{equation}
 \Phi_{{\rm s},m}=-A_m W_m(R)\frac{F_m(R)}{F_m(R_{\rm p})}\cos\psi_m ,
\end{equation}
\begin{equation}
 \psi_m=m[\phi-\phi_m-\Omega_m t+\cot i_m\ln(R/R_{\rm p})] .
\end{equation}
Here $R_{\rm p}=8.275$ kpc is fixed, $i_m$ is the pitch, and $\phi_m$ places a potential minimum at the pivot today. With $s_m=R\sin i_m$ and $d_m=0.13m$ kpc, the radial dependence is
\begin{equation}
 F_m(R)=\frac{R^2(s_m+0.3d_m)}{s_m^2+s_md_m+0.3d_m^2}.
\end{equation}
I taper each mode by multiplying $[1+\tanh((R-R_{\rm in})/w)]/2$ and $[1+\tanh((R_{\rm out}-R)/w)]/2$ to obtain $W_m$, with $w=0.3$ kpc. The inner and outer radii are $(6.6,26.4)$ kpc for $m=2$ and $(8,19.6)$ kpc for $m=3,4$. The search ranges are $[0,2]$ for $f_{\rm bar}$, $[0,800]$ km$^2$ s$^{-2}$ for each $A_m$ before tapering, $[5,25]$ degrees for $i_m$, and all distinct phases. I allow $\Omega_m$ in $[5,35]$ and, when free, $\Omega_{\rm bar}$ in $[25,55]\kms\,{\rm kpc}^{-1}$.

I multiply each potential by its own growth function. For a component with integration time $T_j$, define $u_j=\max[0,\min(1,2+2t/T_j)]$. I use
\begin{equation}
 G_j(t)=10u_j^3-15u_j^4+6u_j^5.
\end{equation}
The component grows from zero at $-T_j$ to full strength at $-T_j/2$ and then rotates at constant amplitude until today. I hold $T_{\rm bar}=543$ Myr fixed even when fitting the bar speed, and set $T_m=2\pi/\Omega_m$ for each spiral. I integrate back to $T=\max_j T_j$.

\subsection{Two velocity integrals}
I use two sets of draws because the likelihood and the normalisation answer different questions. For the likelihood, the 64 draws in Eq.~\eqref{eq:MC} represent the measurement uncertainties of a particular star. For each draw I integrate the planar equations of motion from the present to $-T$ using a kick--drift--kick scheme with steps of 1 Myr for the final search. I evaluate all rotating forces at the time of each kick and evaluate the Shu DF at the end of the orbit.

For the normalisation I need to include velocities far from the measured value. I fix the position $\widetilde{\vec x}_i$ at the median radius and median azimuth of the 64 draws. I then generate $M$ trial velocities $\vec v_j$ from a Gaussian proposal density $g_i$ centred on $(0,\vc)$ at that radius. The radial width is $1.55\,\sigma_{\rm g}$ evaluated at the median radius and the azimuthal width is smaller by a factor $\sqrt{2}$. I use scrambled Sobol points with a separate random shift for each star, holding the underlying points fixed during optimisation.

For every trial velocity I evaluate the initial DF after backward integration and the unperturbed DF at the present point. Dividing by the proposal density compensates for the unequal sampling of velocity space. The ratio of the two sums estimates the fractional change in normalisation,
\begin{equation}
 \widehat{\mathcal R}_i =
 \frac{\sum_{j=1}^{M} f(\widetilde{\vec x}_i,\vec v_j,0)/g_i(\vec v_j)}
 {\sum_{j=1}^{M} f_0(\widetilde{\vec x}_i,\vec v_j)/g_i(\vec v_j)} .
\end{equation}
Using the same velocities in both sums reduces sampling noise. In the limit of exact orbit integration with all perturbations switched off, the two weights agree for every trial velocity because the Shu DF is stationary in $\Phi_0$.

For measurement draw $k$ of star $i$ I approximate
\begin{equation}
 Z_i(\vec x_{ik})\simeq Z_0(R_{ik})\,\widehat{\mathcal R}_i .
\end{equation}
I thus retain the radial variation of the axisymmetric density across the distance uncertainty and assume only that the ratio varies slowly. The numerator of Eq.~\eqref{eq:backnorm} still uses the position and velocity of each individual draw.

\subsection{Numerical comparison}
I use a kick--drift--kick integration and a bounded derivative-free search (COBYQA). For the free bar I first screen speeds between 25 and $55\kms\,{\rm kpc}^{-1}$ at three amplitudes. I refine a candidate from each of three speed intervals and continue from the highest posterior among these candidates and the fixed-speed solution. I also refine the fixed-speed control. I use shorter velocity samples and a 2 Myr step for the initial search. I rank the final candidates with 64 measurement draws, $M=256$ and a 1 Myr step. I evaluate the reported likelihoods with $M=1024$ and repeat the calculation with a new randomisation and a 0.5 Myr step. The search has a finite evaluation budget and may miss other maxima.

\subsection{Residual velocity maps}\label{app:maps}
The likelihood measures the fit to individual velocities, whereas Fig.~\ref{fig:orbitresiduals} asks whether the models reproduce the mean motions in the same regions of the disc. I assign stars to $2\times2$ kpc cells using the median radius and azimuth of their measurement draws in the axisymmetric reference frame. Requiring at least five stars leaves 1715 Cepheids in 81 cells. I keep this assignment and the axisymmetric posterior disc membership weights $w_i$ fixed in both columns. This cut applies only to the figure and its summary statistics.

For each model I transform the 64 measurement draws to its fitted Solar frame and average the resulting velocities for each star. I evaluate the mean disc velocity predicted by the DF at the star's median position in that frame using the same 1024 trial velocities employed for the normalisation. In the axisymmetric case the predicted radial mean vanishes. For component $a=R,\phi$ and cell $C$, I plot
\begin{equation}
 \Delta\langle v_a\rangle_C =
 \frac{\sum_{i\in C} w_i\left(\overline{v}_{a,i}^{\,\rm obs}
 -\langle v_a\rangle_{{\rm DF},i}\right)}
 {\sum_{i\in C}w_i}.
\end{equation}
In particular, the azimuthal prediction includes the lag of the disc population relative to circular motion. The two columns compare separately fitted models, so the change includes the response of the fitted background and Solar frame.

\section{From radial force to surface density}\label{app:rar}
I adopt the empirical prescription of \citet{rar16},
\begin{equation}
 \frac{\vc^2(R)}{R}=\frac{g_{\rm bar}}{1-\exp[-\sqrt{g_{\rm bar}/g_\dagger}]},
 \qquad g_\dagger=1.2\times10^{-10}\ {\rm m\,s^{-2}}.
\end{equation}
I invert this monotonic relation and subtract the squared bulge speed tabulated by \citet{mcg19} from $Rg_{\rm bar}$. I assign the remaining force to a single disc of stars and gas with vertical density $\Sigma(R)e^{-|z|/h_z}/(2h_z)$, where $h_z=0.3$ kpc. Defining $J_n$ as the Bessel function of the first kind, I evaluate
\begin{equation}
 \widetilde\Sigma(k)=\int_0^\infty R J_0(kR)\Sigma(R)\,{\rm d}R,
\end{equation}
\begin{equation}
 v_{\rm disc}^2=2\pi GR\int_0^\infty
 \frac{k J_1(kR)}{1+kh_z}\widetilde\Sigma(k)\,{\rm d}k.
\end{equation}
I multiply a cubic spline with non-negative coefficients $b_j$ and 1 kpc knot spacing from 0 to 22 kpc by $50\exp[(8-R)/3.4]\surf$, with $R$ in kpc. I hold the spline factor constant outside its domain. I evaluate the transforms out to 50 kpc and $30\,{\rm kpc}^{-1}$. On a 0.25 kpc grid from 4 to 19 kpc I minimise
\begin{equation}
 \sum_R\left(\frac{v_{\rm disc}^2-v_{\rm target}^2}
 {600\,{\rm km^2\,s^{-2}}}\right)^2+
 0.6^2\sum_j(\Delta^2 b_j)^2 .
\end{equation}
Here $v_{\rm target}^2$ is the bulge-subtracted target. The scale in the denominator fixes the smoothing convention. I propagate 6000 complete curve draws from the reference axisymmetric chain and 12\,000 from the free-centre chain through this deterministic inversion. The shaded regions exclude scatter in the RAR, uncertainty in the bulge and the freedom in the outer continuation.
For $f=(R-10)/6$ with $R$ in kpc I define the comparison profile by $\Sigma_{\rm exp}(R)=\Sigma(10)^{1-f}\Sigma(16)^f$. I subtract it separately from each reconstruction. 
\subsection{A separate mass decomposition}\label{app:mass}
I fit the posterior mean speeds at 5, 7, 9, 10.5, 13, 16 and 19 kpc. I weight each trial mass model by $\exp(-\chi^2/2)$, using the full covariance of these speeds plus $(5\kms)^2$ on the diagonal to allow for structure absent from the smooth mass model. This is a conditional approximation to the curve constraints and reuses no RAR information.

I use a Hernquist bulge of scale 0.6 kpc, a razor-thin exponential stellar disc and an exponential gas disc of mass $1.2\times10^{10}M_\odot$ and scale length 6 kpc. I adopt independent uniform distributions for the bulge and stellar masses over $[4,14]\times10^9$ and $[3,8]\times10^{10}M_\odot$, respectively, and for the stellar scale length over 1.8--4 kpc.

For $H_0=70\kms\,{\rm Mpc}^{-1}$ I define $r_{200}=[GM_{200}/(100H_0^2)]^{1/3}$ and $c_{200}=r_{200}/r_{\rm s}$. I subtract the baryons enclosed by $r_{200}$ from $M_{200}$ to normalise the dark halo. With $x=R/r_{\rm s}$ its density is proportional to $[x(1+x)^2]^{-1}$ or, in the Einasto test, to $\exp[-2(x^\alpha-1)/\alpha]$ with $\alpha=0.18$. I sample $M_{200}/(10^{12}M_\odot)$ and $c_{200}$ uniformly in their logarithms over $[0.2,5]$ and $[3,30]$, using two independently scrambled Sobol sequences of $2^{18}$ points each. For the first profile I infer a dark mass within $r_{200}$ of $1.33^{+1.66}_{-0.65}\times10^{12}M_\odot$ and a concentration of $9.4^{+7.6}_{-3.9}$.

\section{Solar acceleration and the dynamical centre}\label{app:accel}
The radial force at the Sun offers a comparison that requires no extrapolation. In units of $10^{-10}\,{\rm m\,s^{-2}}$, I obtain $g_0=\vc^2(R_0)/R_0=2.14\pm0.02$ for the axisymmetric fit. For comparison, the Gaia quasar dipole gives an acceleration magnitude of $2.69\pm0.06$ in the same units \citep{klioner26}. The VLBI value of $5.8\,\mu{\rm as\,yr^{-1}}$ recommended by \citet{macmillan19} corresponds to about 2.67, using the dipole amplitude $|\boldsymbol a|/c$.
At $R_0=8.275$ kpc, attributing the entire Gaia signal to inward circular acceleration gives $262\kms$. If the vectors are aligned, the additional inward acceleration required by the reference Cepheid fit would be about 0.55 in the above units. 

One possible explanation for the discrepancy between
the Solar acceleration inferred from the Cepheids and
that measured from the quasar proper-motion dipole is
that Sgr~A* does not coincide with the dynamical centre
of the Galaxy. This hypothesis is also of interest in
view of the systematically low values of $R_0$ inferred
from the Cepheid kinematics. I therefore repeated the
axisymmetric MAP analysis of the 1893 Cepheids with
measured RVs, allowing the position of the dynamical
centre to vary in the Galactic plane. I distinguished
the heliocentric distance of Sgr~A*, $D_{\rm SgrA}$,
to which I applied the GRAVITY prior, from the distance
to the dynamical centre, $R_0$. I also relaxed the
assumption that Sgr~A* is stationary, so that its
observed longitudinal proper motion constrains the
relative velocity
\begin{equation}
 \mu_{\ell*,{\rm SgrA}} =
 \frac{v_{y,{\rm SgrA}}-v_{y,\odot}}
 {K D_{\rm SgrA}}.
\end{equation}
Allowing the transverse velocity of Sgr~A* to vary
freely improves the Cepheid log-likelihood by 14.8
relative to the reference MAP. The resulting solution
places the dynamical centre approximately 416~pc
from Sgr~A*, predominantly towards the Sun, with
$R_0=7.86$~kpc and $v_{y,{\rm SgrA}}=-12.0\kms$.
The inferred Solar acceleration, however, remains
at $2.15\times10^{-10}\,{\rm m\,s^{-2}}$.

I subsequently included the two in-plane components
of the acceleration measured by \citet{klioner26}
as additional Gaussian constraints, refitting all
parameters of the potential and the DF. The Cepheid
log-likelihood decreases by only 0.9, but the predicted
acceleration increases only marginally, to
$2.16\times10^{-10}\,{\rm m\,s^{-2}}$, leaving a
contribution of $\chi^2\simeq65$ from the two
acceleration constraints alone. Moreover, the inferred
displacement and transverse velocity of Sgr~A* are
difficult to reconcile with circular motion in the
fitted potential, which predicts a circular speed of
approximately $95\kms$ at this displacement. When
I instead require Sgr~A* to move on a prograde circular
orbit about the dynamical centre, the preferred
displacement decreases to about 40~pc, with essentially
no improvement in the agreement with the measured
acceleration. The precise value of this displacement
should be treated with caution, given the limited
constraints that the Cepheids provide on the central
potential. These experiments suggest that relaxing
the assumption of a stationary, centrally located
Sgr~A* can alleviate the tension between the geometric
and kinematic estimates of $R_0$, but cannot readily
account for the amplitude of the quasar proper-motion
dipole within the family of potentials explored here.

\section{Binary pulsar timing}\label{app:pulsar}
A spatially uniform acceleration shared by the Sun and the disc would cancel in relative stellar motions and in pulsar timing. I therefore use three binary pulsars to test the \emph{gradient} of the field. B1913+16 gives the largest discrepancy, but its predicted acceleration depends strongly on distance. These comparisons cannot establish the origin of the difference with the quasar dipole.

I predict differential accelerations from the reference axisymmetric posterior for the three binary pulsars at $|b|<5^\circ$ in Table~I of \citet{donlon24}. For a pulsar at heliocentric distance $s$ along the unit sightline $\hat{\boldsymbol n}$, the predicted differential acceleration is
\begin{equation}
a_{\parallel}(s)=
[\boldsymbol g(\boldsymbol x_\odot+s\hat{\boldsymbol n})
 -\boldsymbol g(\boldsymbol x_\odot)]\cdot\hat{\boldsymbol n}.
\end{equation}
Here $\boldsymbol x_\odot$ is the Solar position and $\boldsymbol g$ is the Galactic acceleration. I used the fitted radial field $g_R=-v_{\rm c}^2(R)/R$ and adopted a separable vertical field $g_z=-\nu_z^2 z/\sqrt{1+(z/h_{\rm v})^2}$, with $\nu_z=74\,{\rm km\,s^{-1}\,kpc^{-1}}$ and $h_{\rm v}=0.35$ kpc. The low-latitude cut limits sensitivity to this fixed vertical prescription.

From the observed binary period derivative $\dot P_{\rm orb,obs}$ I formed
\begin{equation}
a_{\parallel,{\rm obs}}(s)=
\frac{c}{P_{\rm orb}}(\dot P_{\rm orb,obs}-\dot P_{\rm orb,GR})-\mu_{\rm tot}^2s ,
\end{equation}
where $P_{\rm orb}$ is the orbital period, $\dot P_{\rm orb,GR}$ the predicted intrinsic orbital decay, $\mu_{\rm tot}$ the total proper motion and $c$ the speed of light. I used the same distance draw in the Shklovskii correction $\mu_{\rm tot}^2s$ and in the predicted Galactic field. For B1913+16 I sampled the VLBI distance distribution digitised over the range plotted in Fig.~4 of \citet{deller18}. For the other two systems I used lognormal distances matched to the published medians and uncertainty half-widths. I propagated the quoted timing and correction uncertainties as independent Gaussians after removing the first-order distance contribution from the Shklovskii variance. This approximation neglects unreported covariances.

I take positions from the ATNF catalogue \citep{atnf}. For each of 6000 posterior states I draw 128 realisations per system.
\begin{table}[ht]
\caption{Line-of-sight accelerations in mm\,s$^{-1}$\,yr$^{-1}$.}
\centering\small
\begin{tabular}{lrr}\hline\hline
Pulsar & Timing & Axisymmetric\\\hline
J0737$-$3039A & $-4.36^{+18.13}_{-18.13}$ & $-0.52^{+0.07}_{-0.07}$\\
J1125$-$6014 & $-1.44^{+5.37}_{-9.77}$ & $-1.09^{+0.59}_{-1.36}$\\
B1913+16 & $-6.98^{+0.34}_{-0.34}$ & $-3.81^{+1.36}_{-2.64}$\\\hline
\end{tabular}
\end{table}

For B1913+16 the median acceleration residual (timing minus prediction) and its central 68 per cent interval are $-3.11\,[-4.55,-0.53]$ in the units of the table. I compute the residual within each paired draw because distance enters both estimates.


\begin{thebibliography}{99}
\bibitem[Bajkova \& Bobylev(2016)]{bajkova16} Bajkova, A. T., \& Bobylev, V. V. 2016, Astronomy Letters, 42, 567, \href{https://doi.org/10.1134/S1063773716090012}{doi:10.1134/S1063773716090012}
\bibitem[Bennett \& Bovy(2019)]{bennett19} Bennett, M., \& Bovy, J. 2019, MNRAS, 482, 1417
\bibitem[Binney \& Tremaine(2008)]{bt08}
Binney, J., \& Tremaine, S. 2008,
Galactic Dynamics, 2nd ed.
(Princeton, NJ: Princeton University Press)
\bibitem[Binney \& Vasiliev(2023)]{binneyvasiliev23}
Binney, J., \& Vasiliev, E. 2023,
MNRAS, 520, 1832
\bibitem[Bovy et al.(2012)]{bovy12} Bovy, J., Allende Prieto, C., Beers, T. C., et al. 2012, ApJ, 759, 131
\bibitem[Bovy(2015)]{bovy15} Bovy, J. 2015, ApJS, 216, 29, \href{https://doi.org/10.1088/0067-0049/216/2/29}{doi:10.1088/0067-0049/216/2/29}
\bibitem[Brand \& Blitz(1993)]{brand93} Brand, J., \& Blitz, L. 1993, A\&A, 275, 67
\bibitem[Caldwell \& Coulson(1987)]{caldwell87}
Caldwell, J.~A.~R., \& Coulson, I.~M. 1987,
AJ, 93, 1090
\bibitem[Dehnen \& Binney(1998)]{db98} Dehnen, W., \& Binney, J. 1998, MNRAS, 294, 429
\bibitem[Dehnen(2000)]{dehnen00}
Dehnen, W. 2000, AJ, 119, 800
\bibitem[Deller et al.(2018)]{deller18} Deller, A. T., et al. 2018, ApJ, \href{https://doi.org/10.3847/1538-4357/aacf95}{doi:10.3847/1538-4357/aacf95}
\bibitem[Donlon et al.(2024)]{donlon24} Donlon, T., II, et al. 2024, Phys. Rev. D, 110, 023026, \href{https://doi.org/10.1103/PhysRevD.110.023026}{doi:10.1103/PhysRevD.110.023026}
\bibitem[Drimmel et al.(2025)]{drimmel25} Drimmel, R., Khanna, S., Poggio, E., et al. 2025, A\&A, 698, A230
\bibitem[Eilers et al.(2019)]{eilers19} Eilers, A.-C., Hogg, D. W., Rix, H.-W., \& Ness, M. K. 2019, ApJ, 871, 120, \href{https://doi.org/10.3847/1538-4357/aaf648}{doi:10.3847/1538-4357/aaf648}
\bibitem[Feng et al.(2026)]{feng26} Feng, Q., Huang, Y., Zhang, H., \& Liu, J. 2026, MNRAS, 546, stag011, \href{https://doi.org/10.1093/mnras/stag011}{doi:10.1093/mnras/stag011}
\bibitem[Fich et al.(1989)]{fich89} Fich, M., Blitz, L., \& Stark, A. A. 1989, ApJ, 342, 272
\bibitem[Foreman-Mackey et al.(2013)]{foreman13} Foreman-Mackey, D., Hogg, D. W., Lang, D., \& Goodman, J. 2013, PASP, 125, 306
\bibitem[Gaia Collaboration et al.(2026)]{klioner26} Gaia Collaboration, Klioner, S. A., et al. 2026, \href{https://arxiv.org/abs/2612.06165}{arXiv:2612.06165}
\bibitem[Gaia DR4 Documentation(2026)]{gaiadr4} Gaia DR4 Documentation. 2026, \href{https://gea.esac.esa.int/archive/documentation/GDR4/index.html}{Gaia Data Release 4 Documentation}, release 1.0
\bibitem[GRAVITY Collaboration(2021)]{gravity21} GRAVITY Collaboration. 2021, A\&A, 647, A59
\bibitem[Hausammann et al.(2019)]{hausammann19} Hausammann, L., Revaz, Y., \& Jablonka, P. 2019, A\&A, 624, A11, \href{https://doi.org/10.1051/0004-6361/201834871}{doi:10.1051/0004-6361/201834871}
\bibitem[Irrgang et al.(2013)]{irrgang13} Irrgang, A., Wilcox, B., Tucker, E., \& Schiefelbein, L. 2013, A\&A, 549, A137, \href{https://doi.org/10.1051/0004-6361/201220540}{doi:10.1051/0004-6361/201220540}
\bibitem[Jiao et al.(2023)]{jiao23} Jiao, Y., Hammer, F., Wang, H., et al. 2023, A\&A, 678, A208
\bibitem[Joy(1939)]{joy39}
Joy, A.~H. 1939, ApJ, 89, 356
\bibitem[Khalil et al.(2025)]{khalil25} Khalil, Y. R., et al. 2025, A\&A, 699, A263
\bibitem[MacMillan et al.(2019)]{macmillan19} MacMillan, D. S., et al. 2019, A\&A, 630, A93
\bibitem[Manchester et al.(2005)]{atnf} Manchester, R. N., Hobbs, G. B., Teoh, A., \& Hobbs, M. 2005, AJ, 129, 1993
\bibitem[McGaugh et al.(2016)]{rar16} McGaugh, S. S., Lelli, F., \& Schombert, J. M. 2016, Phys. Rev. Lett., 117, 201101
\bibitem[McGaugh(2019)]{mcg19} McGaugh, S. S. 2019, ApJ, 885, 87, \href{https://astroweb.case.edu/ssm/models/MW2018modelWSD.dat}{numerical mass model}
\bibitem[McMillan \& Binney(2010)]{mcmillan10}
McMillan, P.~J., \& Binney, J.~J. 2010,
MNRAS, 402, 934
\bibitem[McMillan(2017)]{mcmillan17} McMillan, P. J. 2017, MNRAS, 465, 76, \href{https://doi.org/10.1093/mnras/stw2759}{doi:10.1093/mnras/stw2759}
\bibitem[Miyamoto \& Nagai(1975)]{miyamoto75} Miyamoto, M., \& Nagai, R. 1975, PASJ, 27, 533, \href{https://doi.org/10.1093/pasj/27.4.533}{doi:10.1093/pasj/27.4.533}
\bibitem[Mr\'oz et al.(2019)]{mroz19} Mr\'oz, P., Udalski, A., Skowron, D. M., et al. 2019, ApJL, 870, L10
\bibitem[Navarro et al.(1997)]{nfw} Navarro, J. F., Frenk, C. S., \& White, S. D. M. 1997, ApJ, 490, 493
\bibitem[Ou et al.(2024)]{ou24} Ou, X., Eilers, A.-C., Necib, L., \& Frebel, A. 2024, MNRAS, 528, 693, \href{https://doi.org/10.1093/mnras/stae034}{doi:10.1093/mnras/stae034}
\bibitem[Pont et al.(1997)]{pont97}
Pont, F., Queloz, D., Bratschi, P., \& Mayor, M. 1997,
A\&A, 318, 416
\bibitem[Reid \& Brunthaler(2020)]{reid20} Reid, M. J., \& Brunthaler, A. 2020, ApJ, 892, 39
\bibitem[Reid et al.(2019)]{reid19} Reid, M. J., Menten, K. M., Brunthaler, A., et al. 2019, ApJ, 885, 131
\bibitem[Ripepi et al.(2026)]{ripepi26} Ripepi, V., Molinaro, R., Clementini, G., et al. 2026, \href{https://arxiv.org/abs/2612.03559}{arXiv:2612.03559}
\bibitem[Sch\"onrich et al.(2010)]{schonrich10} Sch\"onrich, R., Binney, J., \& Dehnen, W. 2010, MNRAS, 403, 1829
\bibitem[Shu(1969)]{shu69} Shu, F. H. 1969, ApJ, 158, 505
\bibitem[Skowron et al.(2025)]{skowron25} Skowron, D. M., Drimmel, R., Khanna, S., et al. 2025, ApJS, 278, 57
\bibitem[Vauterin \& Dejonghe(1997)]{vauterin97}
Vauterin, P., \& Dejonghe, H. 1997,
MNRAS, 286, 812
\bibitem[Wegg \& Gerhard(2013)]{wegg13} Wegg, C., \& Gerhard, O. 2013, MNRAS, 435, 1874
\bibitem[Zhou et al.(2023)]{zhou23} Zhou, Y., Li, X., Huang, Y., \& Zhang, H. 2023, ApJ, 946, 73
\end{thebibliography}
\end{document}